\documentclass[reprint,aps,prl,superscriptaddress,nofootinbib,floatfix]{revtex4-2}
\usepackage{amsmath,amssymb}
\usepackage{graphicx}
\usepackage{xcolor}
\PassOptionsToPackage{hyphens}{url}
\usepackage[colorlinks=true,linkcolor=blue,citecolor=blue,urlcolor=blue]{hyperref}
\usepackage{orcidlink}

\graphicspath{{figs/}{./}}
\providecommand{\dd}{}\renewcommand{\dd}{\mathrm{d}}
\newcommand{\aperp}{\alpha_\perp}
\newcommand{\apar}{\alpha_\parallel}
\newcommand{\rd}{r_{\rm d}}
\newcommand{\DMp}{(D_M/\rd)'}
\newcommand{\DHp}{(D_H/\rd)'}
\newcommand{\DVp}{(D_V/\rd)'}
\newcommand{\zs}{z_\star}
\newcommand{\Mpch}{\,h^{-1}\,\mathrm{Mpc}}
\newcommand{\MOCKMAXDERIV}{$1.8\sigma$}
\newcommand{\MOCKALPHA}{within $0.3\%$ and $1.1\%$, respectively, the largest deviation being $1.8\sigma$}
\newcommand{\DRCHISTD}{210}
\newcommand{\DRDOFSTD}{$212$}
\newcommand{\DRCHIDER}{240}
\newcommand{\DRDOFDER}{$212$}
\newcommand{\DRCHIFID}{14.1}
\newcommand{\DRLRGONE}{2.2}
\newcommand{\THONE}{1.31\pm0.21}
\newcommand{\QONE}{2.4\pm1.0}
\newcommand{\THTWO}{1.02\pm0.27}
\newcommand{\QTWO}{-0.3\pm1.2}
\newcommand{\THTHREE}{0.95\pm0.23}
\newcommand{\QTHREE}{0.64\pm0.59}
\newcommand{\THFOUR}{2.07\pm0.58}
\newcommand{\QFOUR}{1.18\pm0.74}
\newcommand{\THALL}{1.17\pm0.13}
\newcommand{\WAREA}{33\%}

\newcommand{\OKSTD}{0.083\pm0.074}
\newcommand{\OKDER}{0.106\pm0.073}
\newcommand{\BBPOLY}{0.4}
\newcommand{\TABROWS}{BGS & $0.295$ & $7.89\pm0.16$ & --- & --- & $0.273$ & $24.4\pm2.0\;(24.8)$ & --- & --- & $37.5/22$ \\
LRG1 & $0.510$ & $12.59\pm0.14$ & $0.645\pm0.026$ & $+0.01$ & $0.503$ & $16.4\pm2.9\;(20.3)$ & $2.70\pm0.55\;(1.36)$ & $-0.22$ & $45.6/42$ \\
LRG2 & $0.706$ & $15.87\pm0.18$ & $0.847\pm0.033$ & $+0.01$ & $0.701$ & $18.3\pm3.6\;(17.0)$ & $1.35\pm0.74\;(1.53)$ & $-0.22$ & $53.9/42$ \\
LRG3+ELG1 & $0.930$ & $19.89\pm0.16$ & $1.220\pm0.033$ & $+0.03$ & $0.943$ & $11.6\pm2.4\;(13.7)$ & $2.00\pm0.53\;(1.75)$ & $-0.01$ & $45.2/42$ \\
ELG2 & $1.317$ & $24.34\pm0.37$ & $2.076\pm0.097$ & $+0.36$ & $1.334$ & $14.3\pm3.6\;(9.7)$ & $4.09\pm1.14\;(2.11)$ & $+0.29$ & $40.9/42$ \\
QSO & $1.492$ & $26.09\pm0.58$ & --- & --- & $1.465$ & $12.1\pm1.6\;(8.8)$ & --- & --- & $17.2/22$ \\}
\newcommand{\STDDEV}{0.1}
\newcommand{\STDERRPCT}{$5\%$}
\newcommand{\MOCKPAIRA}{-0.041\pm0.008}
\newcommand{\MOCKPAIRB}{-0.054\pm0.015}
\newcommand{\MOCKEXPA}{-0.037}
\newcommand{\MOCKEXPB}{-0.067}
\newcommand{\PRECLO}{$8\%$}
\newcommand{\PRECHI}{$27\%$}
\newcommand{\PRECELG}{$53\%$}
\newcommand{\DHPDET}{three}
\newcommand{\QZLIST}{$z=0.50$, $0.70$, $0.94$ and $1.33$}
\newcommand{\QFIDLIST}{$-0.09$, $0.04$, $0.16$ and $0.28$}
\newcommand{\THPREC}{$11\%$}
\newcommand{\DRQSODEV}{2.1}
\newcommand{\DRBGSCHI}{$37.5$}
\newcommand{\BBCONST}{0.3}
\newcommand{\BBPOLYCHI}{31}
\newcommand{\BBLRGM}{+0.9}
\newcommand{\BBLRGH}{-1.1}
\newcommand{\XICHITEXT}{$0.7$--$1.4$ for the $52$ points in each anisotropic sample and $0.5$--$2.0$ for the $26$ points in each of the BGS and QSO samples}
\newcommand{\KLO}{$0.9$}
\newcommand{\KHI}{$1.4$}
\newcommand{\RANFRAC}{$2\%$}
\newcommand{\DRCHIOWN}{$216$}
\newcommand{\MOCKVARXI}{$0.74$ and $1.28$}
\newcommand{\MOCKVARDXI}{$0.77$ and $1.27$}
\newcommand{\MOCKCHIXI}{$48$ and $52$}
\newcommand{\MOCKCHIDXI}{$49$ and $52$}
\newcommand{\MOCKXCORR}{$0.04$}

\begin{document}

\title{Measuring the redshift derivatives of cosmic distances\texorpdfstring{\\}{} using baryon acoustic oscillations}

\author{Gong-Bo Zhao\,\orcidlink{0000-0003-4726-6714}}
\email{gbzhao@nao.cas.cn}
\affiliation{Chinese Academy of Sciences South America Center for Astronomy (CASSACA), National Astronomical Observatories, CAS, Beijing 100101, P.R. China}
\affiliation{National Astronomical Observatories, Chinese Academy of Sciences, Beijing 100101, P.R. China}
\affiliation{University of Chinese Academy of Sciences, Beijing 100049, P.R. China}
\date{\today}

\begin{abstract}
We track the baryon acoustic oscillation (BAO) peak with the first
redshift moment of pair counts. To our knowledge, this is the first
BAO measurement of independent transverse and radial distance slopes
within bins. The method assumes no parametric expansion history.
We test it on light-cone mocks. The ten DESI DR1 slopes agree with
Planck $\Lambda$CDM. We find $D_M'/D_H=\THALL$, consistent with
spatial flatness. For DR1, with broad priors, the slopes increase the
inverse area of the BAO-only $95\%$ contour in $(w_0,w_a)$ by $50\%$.
\end{abstract}

\maketitle

\textit{Introduction.}---The discovery of cosmic acceleration with
Type Ia supernovae \cite{Riess1998,Perlmutter1999} made the expansion
history a central question in cosmology. Baryon acoustic oscillations
(BAO) provide a standard ruler for tracing this history. Sound waves
in the primordial photon--baryon plasma
\cite{PeeblesYu1970,SunyaevZeldovich1970} imprint the sound horizon at
the drag epoch, $\rd$, on the matter distribution \cite{EisensteinHu1998}.
This scale appears as a peak near $100\Mpch$ in the galaxy correlation
function \cite{Eisenstein2005} and as oscillations in the power spectrum
\cite{Cole2005}. Its apparent size across and along the line of sight
measures the transverse comoving distance $D_M(z)$ and the Hubble
distance $D_H(z)=c/H(z)$ in units of $\rd$, respectively
\cite{SeoEisenstein2003,BlakeGlazebrook2003,AlcockPaczynski1979,PadmanabhanWhite2008}.
Galaxy surveys have measured BAO distances to subpercent precision
\cite{Alam2017,Alam2021,DESI2024III,DESIDR2II}. Some combinations of BAO,
cosmic microwave background and supernova data favor dynamical dark energy
\cite{DESI2024VI,DESIDR2II,Zhao2017NatAs,Gu2025}. The significance of this
preference depends on the data sets and the statistical interpretation
\cite{Efstathiou2025,Efstathiou2026}.

A standard BAO fit assigns each distance to one effective redshift.
Yet a peak that moves across the bin carries more information than
its mean position. To first order, the shifts on either side of the
mean pair redshift cancel in the average. Weighting each pair by its
redshift offset retains this motion. This distinction matters because in a spatially flat
Friedmann--Lema\^itre--Robertson--Walker (FLRW) universe,
$\dd D_M/\dd z=D_H$ for any expansion history \cite{Clarkson2008},
while $\dd\ln D_H/\dd z$ determines the deceleration parameter.

Previous tests have combined distances at different redshifts
\cite{Sahni2014,ZhaoCai2026,LiuZhao2026}, reconstructed the transverse
slope from supernovae and compared it with radial BAO
\cite{LHuillier2017,Shafieloo2018}, or estimated slopes from published
BAO distances \cite{Gao2025,Gong2026,Sapone2026}. Tomographic fits
resolve evolution using overlapping slices and their covariance
\cite{Zhao2017tomo,Wang2017tomo,YWang2018,Zheng2019}.

Evolution can also be modeled within a bin. Percival et al.~\cite{Percival2007BAO} folded a spline for $D_V(z)$ into the survey
window. A power law was fitted to the isotropic dilation of the
Lyman-$\alpha$ forest \cite{Slosar2013}. Redshift weights have been
optimized for parametrized distance evolution
\cite{Zhu2015,Zhu2016,Zhu2018,Wang2018,Zhao2019} and growth
\cite{Ruggeri2017,Ruggeri2019}. In Refs.~\cite{Zhu2018,Wang2018} a common
distance expansion relates the two dilations. A related first moment
of individual galaxy redshifts enters maps of angular redshift
fluctuations \cite{HernandezMonteagudo2021}.

In this Letter, we extract the redshift derivative of the correlation
function from the same pairs used in the standard BAO fit. We allow
the transverse and radial dilations to vary independently within
each anisotropic sample, so that $\dd D_M/\dd z=D_H$ becomes a testable
prediction. We validate the method on $N$-body light-cone mocks and
apply it to the first data release (DR1) of the Dark Energy
Spectroscopic Instrument (DESI) \cite{DESIDR1}.

\begin{figure*}[t]
\includegraphics[width=\textwidth]{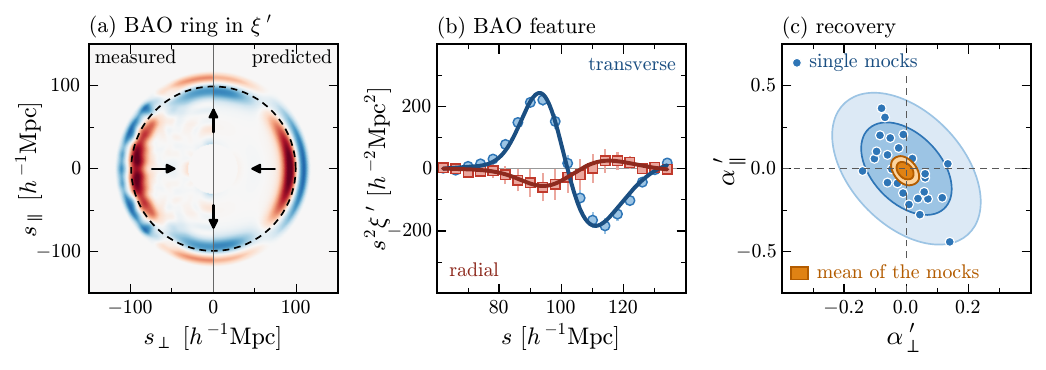}
\caption{BAO evolution in 25 reconstructed AbacusSummit light-cone
mocks of luminous red galaxies (LRGs). (a) The slope $\xi'$ of
Eq.~(\ref{eq:slope}), multiplied by $s^2$, in $0.45<z<1.05$. We subtract a smooth cubic in $s$ in each $\mu$ bin and fade the map to zero between $s=110$ and $118\Mpch$ \cite{SM}.
The axes rescale angle and redshift separation
by fixed factors. As redshift increases, a fixed comoving ruler subtends
a smaller angle $\rd/D_M$ and a larger redshift interval $\rd/D_H$
(arrows). The left half shows the mock mean and the right half the prediction.
The scale runs from $-220$ (blue) to $+220\,h^{-2}\,{\rm Mpc}^2$ (red).
The dashed circle marks the sound horizon. (b) The same feature
across (transverse, blue circles) and along (radial, red squares) the line
of sight, formed from the monopole and the quadrupole of $\xi'$ with the
weights for the wedges $\mu<0.3$ and $\mu>0.7$, respectively. Bars show
standard errors of the mock mean. Neighboring points are strongly
correlated. The curves use the template fitted to $\xi$ and the
distance evolution of the simulation, with no fit to $\xi'$.
Fitting an overall amplitude gives $1.03\pm0.06$. (c) Dilation slopes
recovered in $0.4<z<0.8$ using fiducial comoving coordinates in the
true cosmology. Both slopes then vanish in theory (lines). Points show the
25 individual fits. Blue regions show the expected $68\%$ and $95\%$
scatter from a single-mock posterior. Orange contours enclose $68\%$
and $95\%$ of the posterior for the mock mean.}
\label{fig:money}
\end{figure*}

\textit{Method.}---The correlation function of a redshift bin, $\xi(s,\mu)$,
is estimated from all the galaxy pairs in the bin \cite{LandySzalay1993},
where $s$ is the separation of a pair and $\mu$ is the cosine of the angle
between the separation and the line of sight. We define the pair redshift
as the mean redshift of the two galaxies. When we expand the correlation
function about the weighted mean pair redshift, the first-order term
cancels in the usual average
\cite{Samushia2014,Zhao2019,Hou2021,Chen2024}. We recover this term
by weighting pairs above and below the mean redshift with opposite
signs. At fixed $(s,\mu)$ this centered first moment gives the slope
$\xi'(s,\mu)$ of a linear fit in pair redshift, with weights
proportional to the random pair counts. We measure both moments before
fitting independent broadband terms for each.

We use 25 LRG light-cone mocks based on the AbacusSummit $N$-body
simulations
\cite{Maksimova2021,Garrison2021,Hadzhiyska2022compaso,Hadzhiyska2022lc,Hadzhiyska2023,Yuan2022}.
The simulations use boxes $2\,h^{-1}\,\mathrm{Gpc}$ on a side and a flat
$\Lambda$CDM cosmology with $\Omega_{\rm m}=0.3152$ \cite{Planck2018}.
Recording halos as they cross the observer's past light cone preserves
the continuous evolution of clustering and distances. Each mock
contains $4.3$ million galaxies over $4056\,{\rm deg}^2$ at
$0.4<z<1.1$, with statistical power per bin comparable to DESI DR1.

To visualize the motion of the BAO peak, we convert angular and
redshift separations to lengths using two fixed factors
[Fig.~\ref{fig:money}(a,b)]. As redshift increases, the angle
$\rd/D_M$ subtended by the ruler decreases and its redshift extent
$\rd/D_H$ increases. The BAO ring therefore contracts across the
line of sight and stretches along it. The sign change in $\xi'$
across the ring reverses between these directions. In the mean of
the reconstructed mocks, the transverse signal exceeds $10\sigma$
in individual separation bins. The prediction uses the template
fitted to $\xi$ and the simulation's $D_M$ and $D_H$ evolution,
with no parameters fitted to $\xi'$ \cite{SM}.

The slope is computed as follows. Let $t$ be the redshift of a pair relative
to the center of the redshift bin. Then
\begin{equation}
\xi'(s,\mu)=\frac{\langle\xi\,t\rangle-\langle\xi\rangle\langle t\rangle}
{\langle t^2\rangle-\langle t\rangle^2},
\label{eq:slope}
\end{equation}
where the averages use random pairs in each $(s,\mu)$ bin. We define
\begin{equation}
\langle\xi\,t^n\rangle=\frac{[DD-2DR+RR]_n}{RR},\qquad
\langle t^n\rangle=\frac{[RR]_n}{RR}.
\label{eq:moments}
\end{equation}
Here $DD$, $DR$ and $RR$ are the normalized counts of the galaxy-galaxy,
galaxy-random and random-random pairs, and $[\,\cdot\,]_n$ denotes the same
counts with each pair weighted by $t^n$. For $n=0$ the first expression
is the standard estimator of $\xi$. More generally, correlation function
estimators can use basis functions of the two galaxy redshifts
\cite{StoreyFisher2021}. Here $t$ is a sum of two single-galaxy terms,
so the standard and weighted counts require only one pass over the pairs
(see the End Matter).

\begin{figure*}[t]
\includegraphics[width=\textwidth]{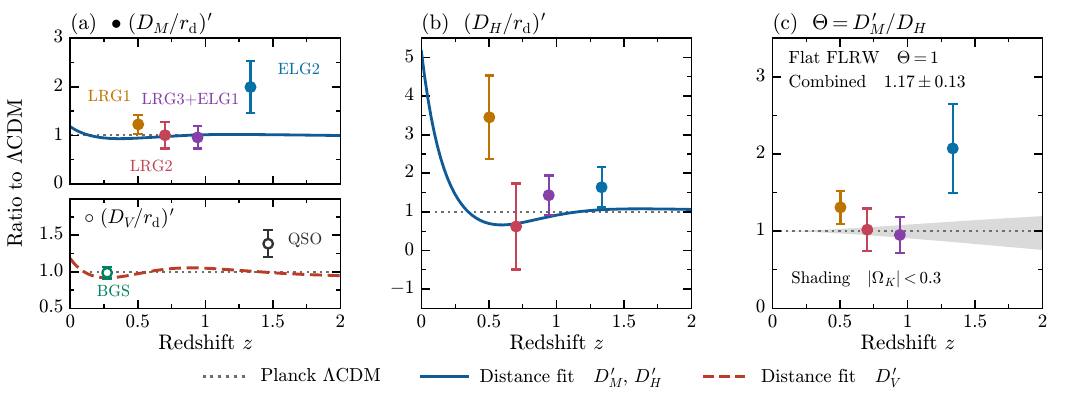}
\caption{DESI DR1 distance slopes at $\zs$ with $68\%$ intervals.
Colors identify the samples labeled in (a). In (a) and (b) each
slope is divided by its own Planck $\Lambda$CDM prediction (dotted
line at unity). A single flat $w_0w_a$CDM fit to the distances alone,
including Lyman-$\alpha$, predicts all three curves. (a) The upper
panel shows $\DMp$ (filled circles, solid blue prediction) and the
lower panel shows $\DVp$ for BGS and QSOs (open circles, dashed red
prediction). (b) $\DHp$ (solid blue prediction). The reference slope
is negative, so ratios above unity correspond to more negative slopes.
(c) $\Theta$ from Eq.~(\ref{eq:theta}). The dotted line is the flat
FLRW prediction. Shading illustrates $|\Omega_K|<0.3$ at fixed
fiducial $H_0D_M/c$.}
\label{fig:dr1}
\end{figure*}

Equation~(\ref{eq:slope}) requires no model for the redshift evolution.
It integrates the correlation function against a signed kernel,
$\xi'=\int\dd z\,K(z)\,\xi(z)$ with $K(z)=n(z)(z-\bar z)/m_2$, where $n(z)$ is
the normalized redshift distribution of the random pairs in the given bin of
$(s,\mu)$, and $\bar z$ and $m_2$ are its mean and variance. As $K$ integrates
to zero, an integration by parts gives
\begin{align}
\xi'&=\int\dd z\,W(z)\,\frac{\partial\xi}{\partial z},\nonumber\\
W(z)&=\frac{1}{m_2}\int_z^{\infty}\dd z'\,n(z')\,(z'-\bar z).
\label{eq:window}
\end{align}
The window $W$ is nonnegative and integrates to unity. Thus $\xi'$
measures a weighted mean of the local redshift derivative. The mean
redshift of $W$ is $\zs\equiv\int\dd z\,z\,W(z)=\bar z+m_3/(2m_2)$,
where $m_3$ is the third central moment of $n(z)$. For a linear or
quadratic dependence of $\xi$ on redshift, the slope is exact at
the pivot $\zs$ of that $(s,\mu)$ bin. Higher orders enter through
the width of $W$ (see the End Matter).

The linear weight minimizes the variance in the pair-noise limit.
For a general weight $g(t)$, the estimator must vanish for constant
$\xi$ and recover the slope for linear evolution. These conditions require
$\langle g\rangle=0$ and $\langle g\,t\rangle=1$. When the noise is dominated
by the number of pairs, its variance is proportional to $\langle g^2\rangle$,
which is minimized under these two conditions by
$g=(t-\langle t\rangle)/(\langle t^2\rangle-\langle t\rangle^2)$, i.e., by
Eq.~(\ref{eq:slope}). The centering suppresses the covariance of $\xi$
and $\xi'$ in the pair-noise limit. We retain their cross-covariance
in the analysis.

The fixed conversion in Fig.~\ref{fig:money}(a,b) illustrates the
motion of the ring. To keep the peak sharp in the fits, we measure both
$\xi$ and $\xi'$ at fixed fiducial comoving separation and orientation. The BAO feature is then dilated by
$\aperp\equiv(D_M/\rd)/(D_M/\rd)^{\rm fid}$ and
$\apar\equiv(D_H/\rd)/(D_H/\rd)^{\rm fid}$ across and along the line of sight,
respectively. Equal fractional changes of the two scales leave the
Alcock--Paczy\'nski ratio unchanged but contribute to both slopes. We model the
monopole and quadrupole of $\xi'$ by differentiating the BAO template
\cite{Chen2024}, allowing the dilations, amplitude, redshift-space
distortions and broadband terms to evolve [Eq.~(\ref{eq:model}) in the
End Matter]. The two dilation slopes, $\aperp'\equiv\dd\aperp/\dd z$
and $\apar'\equiv\dd\apar/\dd z$, are free parameters. The additional
nuisance parameters enter linearly. The distance
derivatives follow from
\begin{equation}
\Big(\frac{D}{\rd}\Big)'=\alpha'\,\Big(\frac{D}{\rd}\Big)^{\rm fid}
+\alpha\,\Big[\Big(\frac{D}{\rd}\Big)^{\rm fid}\Big]',
\label{eq:deriv}
\end{equation}
evaluated at $\zs$, for $D=D_M$ with $\alpha=\aperp$ and for $D=D_H$ with
$\alpha=\apar$, where a prime denotes a derivative with respect to redshift.
The fiducial cosmology enters both terms and should cancel in their sum. We test this cancellation
using two fiducial cosmologies below (see
Ref.~\cite{PerezFernandez2025} for tests of standard BAO distances).

We use the DESI BAO template and fitting range \cite{DESI2024III,Chen2024}.
The fit to $\xi$ alone sets the weights on the dilation grid. At each grid point we
fit our $\xi$ and $\xi'$ with their full covariance. We average the
conditional slope posteriors without letting $\xi'$ reweight the grid.
We compute the covariance semi-analytically with \textsc{RascalC}
\cite{OConnell2016,Philcox2020,Rashkovetskyi2023,Rashkovetskyi2025}, which we
extended to pairs carrying the redshift weights \cite{SM}.

\textit{Tests on mocks.}---We use the same reconstruction algorithm
and fitting procedure for the 25 mocks and the data
\cite{Eisenstein2007recon,Padmanabhan2012,Paillas2025}. We use the
DESI bins $0.4<z<0.6$ and $0.6<z<0.8$ and test a wider bin,
$0.4<z<0.8$. We analyze each mock twice. When the fiducial
cosmology is the true one, $\alpha=1$ and $\alpha'=0$. In a flat $\Lambda$CDM
fiducial cosmology with $\Omega_{\rm m}=0.25$, we expect
$\aperp'\simeq-0.04$ and $\apar'\simeq-0.07$.

Figure~\ref{fig:money}(c) shows the wide bin in the true cosmology
(see Ref.~\cite{SM} for all six cases). For the mock mean, with
one-fifth the uncertainty of a single mock, we recover the slopes
within \MOCKMAXDERIV\ in every case and the two dilations
\MOCKALPHA. Comparing the two analyses of the same objects largely
cancels sample variance. In the wide bin, $\aperp'$ and $\apar'$ shift by
$\MOCKPAIRA$ and $\MOCKPAIRB$, in agreement with the expected shifts
of $\MOCKEXPA$ and $\MOCKEXPB$. The scatter of individual best fits
is $0.7$--$1.1$ times the estimated single-mock uncertainty.
For 84 degrees of freedom, the mean $\chi^2$ ranges from $84.1$ to
$87.3$ in five cases. The value of $68.9$ in the wide bin with
$\Omega_{\rm m}=0.25$ suggests an overestimated covariance \cite{SM}.
These tests omit magnification and relativistic evolution-bias terms.

\textit{Measurement from DESI DR1.}---We use the public DESI DR1
large-scale structure catalogs \cite{DESIDR1,DESI2024II,Ross2025}.
We follow the DESI BAO binning, weighting and reconstruction
\cite{DESI2024III} for six samples. These comprise the Bright Galaxy
Survey (BGS), two LRG bins, a combined sample of LRGs and emission
line galaxies (ELGs) at $0.8<z<1.1$ \cite{Valcin2026}, ELGs at
$1.1<z<1.6$, and quasars (QSOs). For BGS and QSOs we fit only the
monopoles, obtaining the slope of the isotropic distance
$D_V\equiv(zD_M^2D_H)^{1/3}$.

Figure~\ref{fig:dr1} shows the transverse and radial slopes where
both are measured. Table~\ref{tab:dr1} reports $\DVp$ for all six
samples and the derivative of the Alcock--Paczy\'nski ratio
$F_{\rm AP}\equiv D_M/D_H$ \cite{DESI2024VI} for the four
anisotropic samples. These are two representations of the same
measurements. For the cosmological fits we use the transverse and
radial distances and slopes where available, and $D_V/\rd$ and
$\DVp$ otherwise.
The standard fit uses the DESI correlation functions and covariances
and yields $\chi^2=\DRCHISTD$ for \DRDOFSTD\ degrees of freedom.
Using our own pair counts, adding $\xi'$ to $\xi$ gives
$\Delta\chi^2=\DRCHIDER$ for \DRDOFDER\ additional nominal degrees
of freedom, including \DRBGSCHI\ for $22$ from BGS.
The marginal Gaussian likelihood of the ten slopes gives
$\chi^2=\DRCHIFID$ for the Planck $\Lambda$CDM prediction
\cite{Planck2018} ($p=0.17$). The QSO $\DVp$ lies
$\DRQSODEV\sigma$ above the prediction and the LRG1 $\DHp$ lies
$\DRLRGONE\sigma$ below it. The uncertainties in $\DMp$ or $\DVp$
are \PRECLO--\PRECHI\ of the predicted slopes for five samples and
\PRECELG\ for the higher-redshift ELGs. We detect $\DHp$ at more
than $2\sigma$ in \DHPDET\ of the four anisotropic samples.

\begin{figure}[t]
\includegraphics[width=\columnwidth]{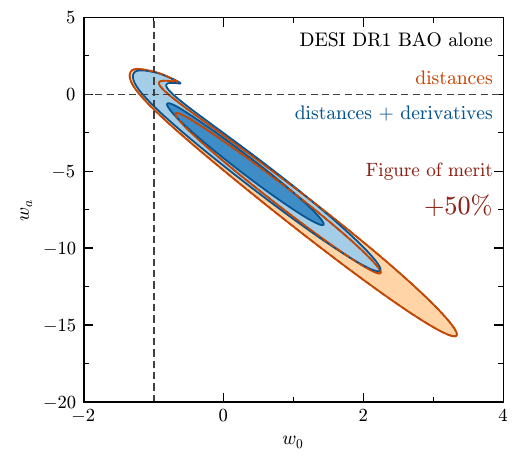}
\caption{The $68\%$ and $95\%$ constraints on the equation of state of dark
energy, $w(a)=w_0+w_a(1-a)$, from BAO alone in a flat universe, using the
DESI DR1 distances (orange) and the same distances with their redshift
derivatives added (blue). The gray dashed lines show $w_0=-1$ and $w_a=0$, which
cross at the $\Lambda$CDM model. The figure of merit is the inverse
of the area of the $95\%$ contour.}
\label{fig:w0wa}
\end{figure}

\textit{Implications.}---We can test spatial flatness without
specifying a dark energy model. In an FLRW universe,
\begin{equation}
\Theta\equiv\frac{\DMp}{D_H/\rd}
=\Big[1+\Omega_K\Big(\frac{H_0D_M}{c}\Big)^2\Big]^{1/2},
\label{eq:theta}
\end{equation}
which equals unity for any spatially flat expansion history
\cite{Clarkson2008,LHuillier2017,Shafieloo2018,Sapone2026}. The sound
horizon cancels. We measure both numerator and denominator from the
same sample, evaluating $D_H/\rd$ at the slope pivot $\zs$ (see the
End Matter). In order of increasing redshift, the four anisotropic
samples give $\Theta=\THONE$, $\THTWO$, $\THTHREE$ and $\THFOUR$.
To test the flat prediction, we fit a common value by multiplying
the four marginal densities [Fig.~\ref{fig:dr1}(c)]. We obtain
\begin{equation}
\Theta=\THALL,
\end{equation}
consistent with unity. We also infer the deceleration parameter
$q=-1-(1+z)\,\dd\ln D_H/\dd z$ \cite{Sapone2026}. The measurements
$q=\QONE$, $\QTWO$, $\QTHREE$ and $\QFOUR$ at \QZLIST,
respectively, can be compared with the $\Lambda$CDM predictions
of \QFIDLIST. The largest difference occurs in LRG1 and reflects
the same radial slope seen in Fig.~\ref{fig:dr1}(b).

Finite differences of fitted dilations probe changes between bin
averages. The first moment retains changes within each bin that leave
these averages unchanged. Comparing the two estimates with their
cross-covariance gives $\chi^2=9.87$ for six degrees of freedom
($p=0.13$), with mild tension in the transverse projection alone
($p=0.039$) \cite{SM}.

Figure~\ref{fig:w0wa} shows the BAO-only constraints on
$w(a)=w_0+w_a(1-a)$ \cite{ChevallierPolarski2001,Linder2003}
in a flat universe. We adopt broad uniform priors on $w_0$, $w_a$,
$\Omega_{\rm m}$ and $H_0\rd$ and include DR1 Lyman-$\alpha$ forest BAO
\cite{DESI2024IV}. We retain the full distance--slope covariance
within each sample and treat different samples as independent \cite{SM}.
The slopes suppress the long tail toward large $w_0$ and negative
$w_a$, reducing the $95\%$ area by $\WAREA$ and raising its inverse by
$50\%$. The central $68\%$ intervals for $w_0$ and $w_a$ narrow by
$23\%$ and $24\%$, respectively.

This gain exceeds the $17\%$ typical of simulated data with the same
errors. The Supplemental Material traces the difference to the tail of
the distance-only posterior and to the measured slopes of BGS, LRG1
and QSOs, and shows that the gain is unchanged for wider priors \cite{SM}.
In simpler models the improvement is small. For example, in curved
$\Lambda$CDM we obtain $\Omega_K=\OKSTD$ from distances alone and
$\OKDER$ with the slopes \cite{SM}.

\textit{Conclusions.}---The centered first redshift moment of the
same pairs used to measure BAO distances isolates the motion of the
acoustic peak within each bin. Light-cone mocks show this motion
directly and recover the distance slopes for two fiducial cosmologies
within the precision of our tests.

The ten DESI DR1 slopes over $0.1<z<2.1$ agree with $\Lambda$CDM.
They constrain the common $\Theta$ to \THPREC\ without a dark energy model or
a sound-horizon calibration and tighten BAO-only constraints on
dynamical dark energy. A full-shape analysis of the correlation
function or power spectrum could also probe $(f\sigma_8)'$,
complementing redshift-weighted growth measurements
\cite{Ruggeri2017,Ruggeri2019,Mu2026}. This would require modeling
the evolution of tracer bias and other nuisance parameters.
In the Lyman-$\alpha$ forest, within-bin slopes would complement
recent BAO measurements in three redshift intervals
\cite{HerreraAlcantar2026}.

\begin{acknowledgments}
We thank \'Etienne Burtin, Jon\'as Chaves-Montero, Daniel Eisenstein, Andreu Font-Ribera, Cristhian Garcia-Quintero, H\'ector Gil-Mar\'{\i}n, Boryana Hadzhiyska, Jiamin Hou, Dragan Huterer, Qinxun Li, Paul Martini, Seshadri Nadathur, Enrique Paillas, Will Percival, Oliver Philcox, Lado Samushia, Uro\v{s} Seljak, Hee-Jong Seo, Arman Shafieloo, An\v{z}e Slosar, Mariana Vargas-Maga\~na, Yuting Wang, Martin White, Hanyu Zhang, Cheng Zhao, Ruiyang Zhao, and Hong-Ming Zhu for
helpful correspondence. This work was supported by the National Key Research and
Development Program of China under Grant Nos.~2023YFA1607800, 2023YFA1607803
and 2025YFA1614103, and by the National Natural Science Foundation of China
under Grant No.~12525301.
This research used data obtained with the Dark Energy Spectroscopic Instrument (DESI). DESI construction and operations is managed by the Lawrence Berkeley National Laboratory. This material is based upon work supported by the U.S. Department of Energy, Office of Science, Office of High-Energy Physics, under Contract No. DE--AC02--05CH11231, and by the National Energy Research Scientific Computing Center, a DOE Office of Science User Facility under the same contract. Additional support for DESI was provided by the U.S. National Science Foundation (NSF), Division of Astronomical Sciences under Contract No. AST-0950945 to the NSF's National Optical-Infrared Astronomy Research Laboratory; the Science and Technology Facilities Council of the United Kingdom; the Gordon and Betty Moore Foundation; the Heising-Simons Foundation; the French Alternative Energies and Atomic Energy Commission (CEA); the National Council of Humanities, Science and Technology of Mexico (CONAHCYT); the Ministry of Science and Innovation of Spain (MICINN), and by the DESI Member Institutions: \url{https://www.desi.lbl.gov/collaborating-institutions}. The DESI collaboration is honored to be permitted to conduct scientific research on I'oligam Du'ag (Kitt Peak), a mountain with particular significance to the Tohono O'odham Nation. Any opinions, findings, and conclusions or recommendations expressed in this material are those of the author(s) and do not necessarily reflect the views of the U.S. National Science Foundation, the U.S. Department of Energy, or any of the listed funding agencies.

\end{acknowledgments}

\textit{Data availability.}---The distances and slopes in both
representations and their full covariance and correlation matrices
are publicly available at \url{https://github.com/icosmology/bao-redshift-derivatives-data} \cite{DataRelease},
with a description of their use in the Supplemental
Material \cite{SM}. The DESI DR1 catalogs and the AbacusSummit light cones
are public \cite{DESIDR1,Hadzhiyska2023}.

\clearpage
\begin{center}\textbf{End Matter}\end{center}

\begin{table*}[t]
\caption{DESI DR1 BAO measurements. We quote $D_V/\rd$ and
$F_{\rm AP}=D_M/D_H$ at $z_{\rm eff}$ and their redshift derivatives
at $\zs$. Entries are posterior medians and half-widths of the
central $68.27\%$ intervals. Parentheses give the Planck $\Lambda$CDM
slope predictions. We give Pearson correlations for the two distance
observables ($r_D$) and their slopes ($r_{\rm slope}$) before the tail cut. BGS and QSOs constrain only the isotropic scale.
The last column gives the change in $\chi^2$ and the additional
nominal degrees of freedom when adding $\xi'$. Tables~S1 and S4
give the redshift ranges and the transverse and radial results \cite{SM}.}
\label{tab:dr1}
\setlength{\tabcolsep}{3.2pt}
\begin{ruledtabular}
\begin{tabular}{lccccccccc}
Tracer & $z_{\rm eff}$ & $D_V/\rd$ & $F_{\rm AP}$ & $r_D$ &
$\zs$ & $\DVp$ & $F_{\rm AP}'$ & $r_{\rm slope}$ & $\Delta\chi^2/{\rm dof}$\\
\hline
\TABROWS
\end{tabular}
\end{ruledtabular}
\end{table*}

\begin{figure*}[t]
\includegraphics[width=0.98\textwidth]{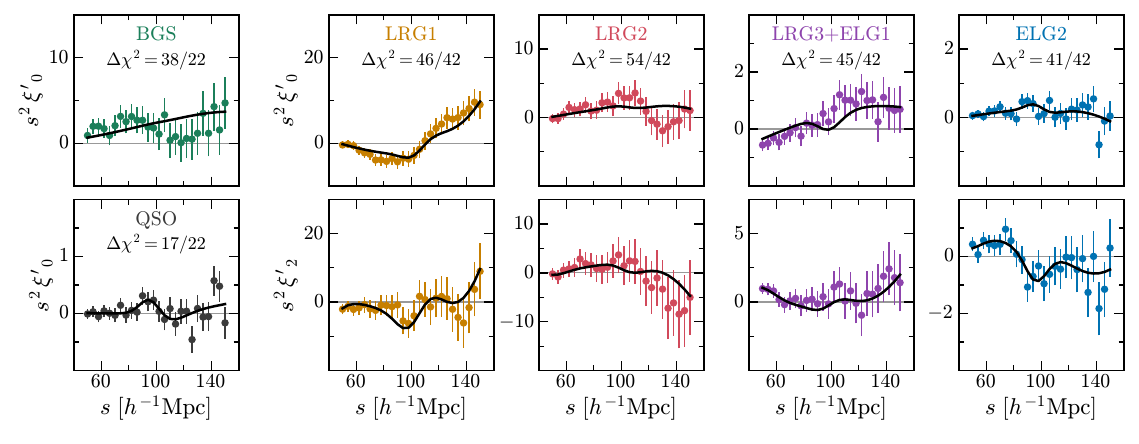}
\caption{DESI DR1 measurements of $s^2\xi'_\ell$ (points) and fitted
models (curves), in units of $100\,h^{-2}\,{\rm Mpc}^2$. We fit only
the monopole for BGS and QSOs (left column), and both the monopole
(top) and quadrupole (bottom) for the other samples. The bars show
diagonal errors. Each $\Delta\chi^2$ refers to the whole sample
(Table~\ref{tab:dr1}).}
\label{fig:fits}
\end{figure*}

\textit{Appendix A: The estimator.}---We describe how Eq.~(\ref{eq:slope})
is evaluated. Let $w_i$ be the weight of object $i$ at redshift $z_i$, in a
redshift bin centered at $z_{\rm c}$. After reconstruction, the standard
estimator is
\begin{equation}
\xi(s,\mu)=\frac{DD-2DS+SS}{RR},
\label{eq:LS}
\end{equation}
where $D$ and $S$ denote the displaced galaxies and the shifted randoms, which
replace the galaxies and the randoms in the numerator of
Eq.~(\ref{eq:moments}), and $R$ denotes the unshifted randoms
\cite{Padmanabhan2012}. Each term is the sum of $w_iw_j$ over the pairs in a
bin of $(s,\mu)$, divided by the same sum over all the pairs of the two
catalogs. We give each object the complex weight
\begin{equation}
\tilde w_i=w_i\,[1+i\epsilon\,(z_i-z_{\rm c})],\qquad\epsilon=10^{-30},
\label{eq:cw}
\end{equation}
and evaluate Eq.~(\ref{eq:LS}) with these weights, both in the sums over the
pairs and in their normalization \cite{SquireTrapp1998,Martins2003}. To first
order in $\epsilon$,
$\tilde w_i\tilde w_j=w_iw_j(1+2i\epsilon t)$ with $t=(z_i+z_j)/2-z_{\rm c}$.
The real part gives $\xi$. If the weighted mean of $t$ is the
same in the normalizations of $DD$, $DS$, $SS$ and $RR$, then
$\mathrm{Im}\,\xi[\tilde w]/(2\epsilon)$ gives the numerator of
Eq.~(\ref{eq:slope}). Otherwise each count carries its own centering
term \cite{SM}. The mean redshift of random pairs in the same
$(s,\mu)$ bin,
\begin{equation}
\bar z[\tilde w]=\frac{\sum_{RR}\tilde w_i\tilde w_j\,(z_i+z_j)/2}
{\sum_{RR}\tilde w_i\tilde w_j},
\label{eq:zbar}
\end{equation}
has imaginary part $2\epsilon(\langle t^2\rangle-\langle t\rangle^2)$.
We implement the slope estimator as
\begin{equation}
\xi'(s,\mu)=\frac{{\rm Im}\,\xi[\tilde w]}{{\rm Im}\,\bar z[\tilde w]}.
\label{eq:slopeim}
\end{equation}
One set of pair counts thus gives both $\xi$ and $\xi'$. We count
pairs between and within redshift slices of width $0.01$ and use
slice centers for both moments. For independent uniform offsets
within a slice, the unresolved contribution to the pair-redshift
variance is $0.01^2/24$, about $0.2\%$ of the LRG variance.
We use the post-reconstruction redshifts of $D$ and $S$.

We normalize Eq.~(\ref{eq:slope}) in each $(s,\mu)$ bin because the
pair redshift distribution depends on separation and orientation
\cite{Obuljen2021}. Both galaxies must lie within the redshift bin.
For the DESI samples the denominator of
Eq.~(\ref{eq:slope}) is larger for transverse pairs than for radial ones at
the BAO scale, by $8\%$ for QSOs and up to $60\%$ for LRGs.
For $\xi=\xi_0+\xi_1(z-\zs)+\xi_2(z-\zs)^2$, Eq.~(\ref{eq:slope})
returns $\xi_1$ exactly at the pivot of each $(s,\mu)$ bin. In
practice we use one representative $\zs$ per sample, computed from
random pairs with $88<s<112\Mpch$. As a geometric check,
we apply the measured redshift weights to the model dilations. The
induced changes in the distance slopes are below $0.5\%$ for seven
representative cosmologies \cite{DESIDR2II,SM}. For the distance-only
fit in Fig.~\ref{fig:dr1}, the largest change is $1.6\%$ for
$\DVp$ of the QSOs, below $0.1\sigma$.

\predisplaypenalty=0\relax
\textit{Appendix B: Model and fit.}---We use the DESI BAO model
\cite{DESI2024III,Chen2024} implemented in \textsc{desilike}.
The template includes the dilations $(\aperp,\apar)$, damping
scales $\Sigma_\perp$, $\Sigma_\parallel$ and $\Sigma_s$, and the
Kaiser factor \cite{Kaiser1987} with bias $b$ and a free rescaling
$\dd\beta$ of $f/b$. We add two broadband terms to the monopole and
four to the quadrupole. We write
\begin{equation}
\xi_\ell(s)=B\,T_\ell(s;\aperp,\apar,\dd\beta)+\sum_n a_{\ell,n}A_{\ell,n}(s),
\label{eq:xi_model}
\end{equation}
where $T_\ell$ is the template of Ref.~\cite{Chen2024} for a fixed bias,
$B\propto b^2$ is its amplitude, and $A_{\ell,n}$ are the broadband terms.
We differentiate this model at the same $\aperp$, $\apar$ and
$\dd\beta$, computing the dilation derivatives by central differences
with step $0.002$. This gives
\begin{align}
\xi'_{\ell}(s)=\;&B\Big[\aperp'\frac{\partial T_\ell}{\partial\aperp}
+\apar'\frac{\partial T_\ell}{\partial\apar}
+\dd\beta'\,\frac{\partial T_\ell}{\partial\,\dd\beta}\Big]\nonumber\\
&+B'\,T_\ell+\sum_n a'_{\ell,n}A_{\ell,n}(s),
\label{eq:model}
\end{align}
where $\aperp'$, $\apar'$, $\dd\beta'$, $B'$ and $a'_{\ell,n}$ are free.
We hold the damping scales fixed within each bin. Marginalizing
over them does not test evolution of the residual peak width
\cite{SM}.

For anisotropic samples we fit $\xi_0$, $\xi_2$, $\xi'_0$ and
$\xi'_2$ in $4\Mpch$ bins over $48<s<152\Mpch$, giving 104 data
points and 20 parameters. We use grid spacings of $0.005$ in
$\aperp$ and $\apar$ and $0.1$ in $\dd\beta$. At each grid point
we solve analytically for 17 linear coefficients. These comprise
$B$ and six broadband coefficients for $\xi_\ell$, and
$B\aperp'$, $B\apar'$, $B'$, $B\,\dd\beta'$ and six broadband
coefficients for $\xi'_\ell$. For BGS and QSOs we set
$\aperp=\apar=\alpha_V$ and $\dd\beta=1$ and fit only the monopoles.

We weight each grid point by the prior times the profile likelihood
of $\xi_\ell$ alone. We draw the linear coefficients from the
conditional Gaussian, retaining the best-fit sign of $B$, and
divide each $B\alpha'$ by $B$ to recover the slope. We use flat
priors on the linear coefficients and uniform priors of $[0.8,1.2]$
on $\aperp^{2/3}\apar^{1/3}$ and $\apar/\aperp$ and $[0.7,1.3]$
on $\dd\beta$ \cite{DESI2024III}. The Gaussian damping priors, in
$h^{-1}\,{\rm Mpc}$, are $\Sigma_\perp=3\pm1$,
$\Sigma_\parallel=6\pm2$ ($8\pm2$ for BGS) and $\Sigma_s=2\pm2$.
We integrate over these scales using three Gauss--Hermite nodes
per scale. Each of the 27 conditional posteriors receives its
quadrature weight times the sum of the grid weights.
Relative to fixed damping, the changes in slope uncertainties
range from $-4\%$ to $+5\%$. Extending the broadband for $\xi'$
shifts the slopes by less than $\BBPOLY\sigma$ except for LRG1,
where shifts reach $1.1\sigma$ \cite{SM}.

\textit{Appendix C: The DR1 measurement.}---We follow the DESI procedure
\cite{DESI2024III,Paillas2025} using DR1 v1.5 \cite{DESIDR1,Ross2025}
and all 18 random catalogs.
Our $\xi$ agrees with the released one within the random-catalog noise
\cite{SM}. Using the DESI data vector and covariance we recover the
released dilations to within $\STDDEV\sigma$ and their errors to
within \STDERRPCT. At the highest-weight damping node we evaluate
$\Delta\chi^2=\chi^2(\xi,\xi')-\chi^2(\xi)$ with our own data.
For the first term we refit the linear coefficients at the grid point
selected by the released $\xi$. For the second we minimize over the
grid using our $\xi$ alone. The degrees of freedom are nominal.

Figure~\ref{fig:fits} shows the measurements of $\xi'_\ell$ and their fits.
In Table~\ref{tab:dr1} we report distances at $z_{\rm eff}$ and
slopes at $\zs$. These redshifts differ by at most $0.03$.
We use $\alpha(\zs)=\alpha(z_{\rm eff})+\alpha'(\zs-z_{\rm eff})$
in Eq.~(\ref{eq:deriv}) and for $D_H/\rd$ in $\Theta$, a correction
of order $1\%$ or less. We transform each posterior draw at the
appropriate redshift. In particular, we use both distances and both
slopes at $\zs$ to compute $\DVp$ and $F_{\rm AP}'$ \cite{SM}.
The correlation between $\DMp$ and $\DHp$ ranges from $-0.50$
to $-0.43$. In the same four samples, the correlation between
$\DVp$ and $F_{\rm AP}'$ ranges from $-0.22$ to $+0.29$.

\clearpage
\renewcommand{\dbltopfraction}{0.95}\renewcommand{\topfraction}{0.95}\renewcommand{\textfraction}{0.04}
\setcounter{dbltopnumber}{3}\setcounter{topnumber}{3}\setcounter{totalnumber}{5}
\setcounter{figure}{0}\renewcommand{\thefigure}{S\arabic{figure}}
\setcounter{table}{0}\renewcommand{\thetable}{S\arabic{table}}
\setcounter{equation}{0}\renewcommand{\theequation}{S\arabic{equation}}
\renewcommand{\theHfigure}{S\arabic{figure}}
\renewcommand{\theHtable}{S\arabic{table}}
\renewcommand{\theHequation}{S\arabic{equation}}
\onecolumngrid
\begin{center}
{\large\textbf{Supplemental Material for ``Measuring the redshift derivatives of cosmic distances using baryon acoustic oscillations''}}\\[1.2ex]
Gong-Bo Zhao\,\orcidlink{0000-0003-4726-6714}$^{1,2,3}$\\[0.5ex]
{\small\itshape
$^1$Chinese Academy of Sciences South America Center for Astronomy (CASSACA),\\
National Astronomical Observatories, CAS, Beijing 100101, P.R. China\\
$^2$National Astronomical Observatories, Chinese Academy of Sciences, Beijing 100101, P.R. China\\
$^3$University of Chinese Academy of Sciences, Beijing 100049, P.R. China}\\[0.4ex]
{\small\href{mailto:gbzhao@nao.cas.cn}{gbzhao@nao.cas.cn}\quad(\today)}
\end{center}
\vspace{2ex}
\twocolumngrid

Equation, figure and table numbers without the prefix S refer to the Letter.

\section{Summary of the procedure}
\label{sec:recipe}

For DESI DR1 we follow the DESI analysis in our choice of catalogs,
weights, reconstruction, binning and model for $\xi$
\cite{DESI2024III,Paillas2025,Chen2024}. Table~\ref{tab:settings}
lists the settings for each sample.

\begin{enumerate}
\item \textit{Catalogs.} We use version 1.5 of the DR1 large-scale
structure clustering catalogs \cite{DESIDR1,Ross2025}, including 18 random
catalogs per tracer and Galactic cap. For pair counts we multiply
\texttt{WEIGHT} by \texttt{WEIGHT\_FKP}
\cite{DESI2024II,Ross2025,FKP1994}. We compute distances in the DESI
fiducial cosmology, a flat $\Lambda$CDM model with
$\Omega_{\rm m}=0.3152$ \cite{Planck2018}. For the reference slopes
in Fig.~2 we use $h\rd=99.08438\,{\rm Mpc}$.

\item \textit{Reconstruction.} For each tracer and cap we compute
the displacement field once, using the galaxies and all 18 random
catalogs. We run three iterations of
\texttt{IterativeFFTReconstruction} in \textsc{pyrecon}
\cite{Burden2015,XChen2026} with the \textsc{RecSym} convention,
a local line of sight, $20\%$ box padding and the parameters in
Table~\ref{tab:settings}. We use $4\Mpch$ cells except for QSOs,
for which we use $5\Mpch$ cells to stay within the array size limit
of the FFT library. Only completeness weights enter the density field.
We displace the galaxies and randoms to obtain $D$ and $S$, recompute
redshifts from the displaced positions and discard objects outside
the tracer's redshift range. We denote the unshifted randoms by $R$.

\item \textit{Pair counts.} We group the 18 random catalogs into nine
pairs of consecutive files and repeat the counts for each pair. Within
each cap and redshift bin we rescale the weights of $S$ and $R$
separately to match the total weight of $D$. We divide each catalog into
redshift slices of width $0.01$. For every pair of slices we accumulate
the weighted counts $DD$, $DS$, $SS$ and $RR$ in $4\Mpch$ bins of $s$
up to $160\Mpch$ and in $100$ bins of $|\mu|$. The line of sight
points to the pair midpoint. We add the counts from the two caps.

\item \textit{$\xi$ and $\xi'$.} In a bin centered at $z_{\rm c}$ we
assign each object the weight of Eq.~(8), taking $z_i$ to be the
central redshift of its slice. We evaluate Eqs.~(7)--(10) from the
slice counts. We normalize ordered pairs within a catalog by
$(\sum\tilde w)^2-\sum\tilde w^2$ and pairs from distinct catalogs by
the product of their weight sums. We project $\xi$ and $\xi'$ onto
multipoles using the mean Legendre polynomial in each $\mu$ bin,
then average the results over the nine pairs of random files.

\item \textit{Pivot redshift.} From $RR$ at $88<s<112\Mpch$, summed
over $\mu$, we compute the mean $\bar z$, variance $m_2$ and third
central moment $m_3$ of the pair redshift. We set
$\zs=\bar z+m_3/(2m_2)$.

\item \textit{Covariance.} We compute the joint covariance of the
multipoles of $\xi$ and $\xi'$ with a modified version of
\textsc{RascalC}, as described below.

\item \textit{Model.} We compute $\xi_\ell$ with \textsc{desilike}
(\texttt{Damped\allowbreak BAO\allowbreak Wiggles\allowbreak Tracer\allowbreak Correlation\allowbreak Function\allowbreak Multipoles} with
\texttt{BAOPowerSpectrumTemplate}) at the effective redshift of each
sample in the DESI fiducial cosmology. We use \textsc{RecSym} with
the reconstruction smoothing scale and the DESI broadband terms
(\texttt{pcs2}). We tabulate the model for $0.9\leq\aperp\leq1.1$
and $0.8\leq\apar\leq1.25$ in steps of $0.005$, evaluating the two
partial derivatives by central differences with step $0.002$.
We retain the exact quadratic dependence on bias and $\dd\beta$ in
the template, evaluated at a fiducial bias. The amplitude $B$
rescales $b^2$, while $\dd\beta$ rescales $f/b$.

\item \textit{Fit.} For each of the $27$ sets of damping scales we
assign each $(\aperp,\apar,\dd\beta)$ grid point a weight
$e^{-\chi^2/2}$ times its prior. We compute this $\chi^2$ from the
DESI $\xi_\ell$ and covariance, minimizing over seven linear
parameters. At each grid point we then solve for the $17$ linear
parameters of our $\xi_\ell$ and $\xi'_\ell$ using their full joint
covariance. The slopes do not reweight the grid. For BGS and QSOs we
fit only the monopoles, setting $\aperp=\apar=\alpha_V$ and
$\dd\beta=1$. The two steps then use three and seven linear
parameters, respectively.

\item \textit{Derived quantities.} For each set of damping scales we
draw $4\times10^5$ posterior samples ($3\times10^5$ for BGS and QSOs).
We draw a grid point according to its weight, the dilations uniformly
within its cell and $(B,B\aperp',B\apar')$ from their conditional
Gaussian posterior, retaining the best-fit sign of $B$. For the monopole fits we draw
$(B,B\alpha_V')$ instead. We convert each draw to distances at
$z_{\rm eff}$ and derivatives at $\zs$ using Eq.~(4), retaining
$10^4$ draws per tracer sample from the mixture over damping scales.
Table~I reports medians and half-widths of the central $68.27\%$
intervals. To infer a common $\Theta$, we smooth each of the four
marginal densities with a Gaussian of width $0.04$ and multiply them.
For the Gaussian likelihood we estimate means and covariances after
discarding draws that deviate from the median in any fitted component
by more than four half-widths of its 16th--84th percentile interval.
In the reference variables, this removes at most $0.24\%$ of the joint draws. Retaining all draws
changes the means by at most $0.007\sigma$ and the standard deviations
by at most $1.8\%$.
\end{enumerate}

\begin{table}[t]
\caption{Redshift range, reconstruction bias $b$, growth rate $f$,
smoothing scale $\Sigma_{\rm sm}$ and total shot-noise factor
$\alpha_{\rm SN}$ in Eq.~(\ref{eq:rascalc}) for each sample.
The last column includes the contribution from finite random catalogs.}
\label{tab:settings}
\begin{ruledtabular}
\begin{tabular}{lccccc}
Sample & $z$ & $b$ & $f$ & $\Sigma_{\rm sm}$ & $\alpha_{\rm SN}$\\
 & & & & $[h^{-1}{\rm Mpc}]$ & \\
\hline
BGS & $0.1$--$0.4$ & $1.5$ & $0.682$ & $15$ & $0.89079$\\
LRG1 & $0.4$--$0.6$ & $1.99$ & $0.834$ & $15$ & $0.88425$\\
LRG2 & $0.6$--$0.8$ & $1.99$ & $0.834$ & $15$ & $0.88549$\\
LRG3+ELG1 & $0.8$--$1.1$ & $1.6$ & $0.87$ & $15$ & $0.85944$\\
ELG2 & $1.1$--$1.6$ & $1.2$ & $0.9$ & $15$ & $0.71921$\\
QSO & $0.8$--$2.1$ & $2.07$ & $0.928$ & $30$ & $0.94954$\\
\end{tabular}
\end{ruledtabular}
\end{table}

For the mocks we use unit weights, random catalogs five times as
dense as the galaxies, $b=1.99$, $f=0.834$ and a smoothing scale
of $15\Mpch$. As for the data, we use one bias and one growth rate
across the redshift range of each sample. The mock tests therefore
include the effect of holding these parameters fixed during
reconstruction while clustering evolves along the light cone.

\section{Properties of the estimator}
\label{sec:deriv}

We derive the window and weighting properties of Eq.~(1).

\textit{Window.}---In a given $(s,\mu)$ bin, let $n(z)$ be the
normalized redshift distribution of random pairs, with mean $\bar z$
and central moments $m_k=\int\dd z\,n(z)(z-\bar z)^k$. In a narrow
redshift slice the expected excess pair count equals the random
pair count times $\xi(z)$. Summing the weighted counts in Eq.~(2)
over slices gives
\begin{equation}
\langle\xi\,t^k\rangle=\int\dd z\,n(z)\,(z-z_{\rm c})^k\,\xi(z),
\end{equation}
and Eq.~(1) becomes
\begin{equation}
\xi'=\int\dd z\,K(z)\,\xi(z),\qquad K(z)=\frac{n(z)\,(z-\bar z)}{m_2}.
\label{eq:kernel}
\end{equation}
The kernel obeys $\int\dd z\,K=0$ and $\int\dd z\,K\,(z-\bar z)=1$.
Define $W(z)\equiv\int_z^{\infty}\dd z'\,K(z')$. Since $W$ vanishes
at both bin edges, integration by parts gives Eq.~(3). The sign
change of $K$ at $\bar z$ implies that $W$ is nonnegative and peaks
at $\bar z$. A second integration by parts gives
\begin{equation}
\int\dd z\,W(z)\,(z-\bar z)^k=\frac{m_{k+2}}{(k+1)\,m_2},
\end{equation}
which gives $\int\dd z\,W=1$ and the mean redshift $\zs=\bar z+m_3/(2m_2)$.
Table~\ref{tab:pairz} gives the corresponding DR1 redshifts and
pair-redshift dispersions.

\textit{Accuracy.}---Expanding $\partial\xi/\partial z$ in Eq.~(3) about $\zs$
gives
\begin{equation}
\xi'=\frac{\partial\xi}{\partial z}\Big|_{\zs}
+\frac{\sigma_W^2}{2}\,\frac{\partial^3\xi}{\partial z^3}\Big|_{\zs}+\cdots,
\quad
\sigma_W^2=\frac{m_4}{3m_2}-\frac{m_3^2}{4m_2^2},
\label{eq:third}
\end{equation}
where $\sigma_W^2$ is the window variance. The second derivative
drops out because $\zs$ is the mean of $W$. For uniformly distributed
pair redshifts in a bin of width $\Delta$, $\sigma_W^2=\Delta^2/20$.
To isolate the geometric effect we apply Eq.~(1) to $\alpha(z)$
using random pairs at $88<s<112\Mpch$ and average the nine slope
estimates. We insert this slope and
$\alpha(z_{\rm eff})+(\zs-z_{\rm eff})\alpha'$ into Eq.~(4) and
compare the result with the exact distance slope. We test flat $\Lambda$CDM with
$\Omega_{\rm m}=0.25,0.40$, curved $\Lambda$CDM with
$\Omega_{\rm m}=0.3152$ and $\Omega_K=\pm0.1$, and three flat
$w_0w_a$CDM examples from DESI DR2 with CMB and Pantheon+, Union3
or DESY5 \cite{DESIDR2II}. The largest fractional shift is below $0.34\%$
across these seven cases. For the distance-only fit of Fig.~2, the largest shift
is $1.6\%$ for QSOs. This check tests only the geometry, holding the
rest of the correlation template fixed.

\textit{Weight.}---Consider $\int\dd z\,n(z)\,g(z)\,\hat\xi(z)$,
where $\hat\xi(z)$ estimates the correlation from pairs at redshift
$z$. For this estimator to vanish for constant $\xi$ and return the
slope for linear $\xi$, we require $\int\dd z\,n\,g=0$ and
$\int\dd z\,n\,g\,(z-\bar z)=1$. In the pair-noise limit we treat
slices as independent, with variance proportional to
$1/[n(z)\,\dd z]$ in a slice of width $\dd z$. The variance of the
estimator is then proportional to $\int\dd z\,n\,g^2$. Minimizing it
with two Lagrange multipliers gives $g=\lambda_0+\lambda_1(z-\bar z)$.
The constraints fix $\lambda_0=0$ and $\lambda_1=1/m_2$, so
$n\,g=K$ in Eq.~(\ref{eq:kernel}). The estimator is the weighted
least-squares slope.

\textit{Distance variables.}---Let $M=D_M/\rd$, $H_d=D_H/\rd$,
$V=D_V/\rd=(zM^2H_d)^{1/3}$ and $F_{\rm AP}=M/H_d$. We compute
$V$ and $F_{\rm AP}$ at $z_{\rm eff}$ for each anisotropic posterior
draw. For the slopes we first evaluate the dilations at
$\zs$ using $\alpha(\zs)=\alpha(z_{\rm eff})+(\zs-z_{\rm eff})\alpha'$.
With all quantities on the right evaluated at $\zs$, we obtain
\begin{align}
 V'&=\frac{V}{3}\left(\frac{1}{z}+2\frac{M'}{M}
                         +\frac{H_d'}{H_d}\right),\nonumber\\
 F_{\rm AP}'&=F_{\rm AP}\left(\frac{M'}{M}-\frac{H_d'}{H_d}\right).
\label{eq:VF}
\end{align}
For BGS and QSOs the monopole fits give $V$ and $V'$ directly.
For a catalog analyzed in a fiducial cosmology, the dilations
$\alpha=(D/\rd)^{\rm true}/(D/\rd)^{\rm fid}$ have derivatives
\begin{equation}
\alpha'=\alpha\,\Big(\frac{\dd\ln D^{\rm true}}{\dd z}
-\frac{\dd\ln D^{\rm fid}}{\dd z}\Big),
\end{equation}
with $D=D_M$ for $\aperp$, $D=D_H$ for $\apar$, and $D=D_V$ for $\alpha_V$. This gives the values
expected for the mocks analyzed with $\Omega_{\rm m}=0.25$.

\textit{Normalization.}---The complex weights also enter the
normalization of each count. To leading order,
$\mathrm{Im}\,\xi[\tilde w]/(2\epsilon)$ recovers the numerator of
Eq.~(1) when the weighted mean pair redshifts of the normalizing
counts agree. In the DR1 BGS and LRG samples the weighted mean
redshifts of $D$, $S$ and $R$ differ by less than $7\times10^{-4}$.
In a test with the earlier covariance estimate, using real
normalizations with the same counts changed $\xi'$ by at most
$0.09\sigma$ in any $s$ bin and the fitted slopes by at most
$0.003\sigma$.

\begin{table}[t]
\caption{Effective redshift $z_{\rm eff}$ for distances, mean
$\bar z$ and standard deviation $m_2^{1/2}$ of the random-pair
redshift at the BAO scale, and pivot $\zs$ for derivatives in DR1.}
\label{tab:pairz}
\begin{ruledtabular}
\begin{tabular}{lcccc}
Sample & $z_{\rm eff}$ & $\bar z$ & $m_2^{1/2}$ & $\zs$\\
\hline
BGS & $0.295$ & $0.294$ & $0.069$ & $0.273$\\
LRG1 & $0.510$ & $0.508$ & $0.051$ & $0.503$\\
LRG2 & $0.706$ & $0.704$ & $0.051$ & $0.701$\\
LRG3+ELG1 & $0.930$ & $0.934$ & $0.076$ & $0.943$\\
ELG2 & $1.317$ & $1.324$ & $0.126$ & $1.334$\\
QSO & $1.492$ & $1.488$ & $0.328$ & $1.465$\\
\end{tabular}
\end{ruledtabular}
\end{table}

\section{Data products and their use}
\label{sec:products}

We release two representations of the same six samples \cite{DataRelease}.
The reference files contain $(M,H_d,M',H_d')$ for the anisotropic
samples and $(V,V')$ for BGS and QSOs. The alternative files replace
the anisotropic entries by $(V,F_{\rm AP},V',F_{\rm AP}')$. Each
representation includes the full $20\times20$ covariance and
correlation matrices and a separate $10\times10$ distance-only
summary. We select draws in the reference variables, using only the
distances for the distance-only files, and apply the same selection
to the transformed draws. The separate table of all observables and
their cross-correlations uses untrimmed draws. Its entries are
redundant and must not be fitted together.

The two Gaussian approximations need not give identical likelihoods
because Eq.~(\ref{eq:VF}) is nonlinear. All cosmological fits in the
Letter use the reference files. As a check, we repeat the
flat $w_0w_a$CDM analysis with the alternative files, keeping
the priors and the Lyman-$\alpha$ likelihood fixed. Adding slopes
increases the inverse $95\%$ area in the $(w_0,w_a)$ plane by
$53\%$, compared with $50\%$ in the reference analysis.

We supply $z_{\rm eff}$ and $\zs$
separately, together with the mean and variance of the pair redshift.
The pivot also depends on the third central moment.

QSOs overlap in volume with LRG3+ELG1 and ELG2. We set the
cross-sample covariances to zero. One could test this assumption by
omitting the same sky regions from all samples and estimating the
covariance of the resulting shifts. The within-sample tests below
do not address this assumption.

Evaluate model distances at $z_{\rm eff}$ and their redshift
derivatives at $\zs$. We compute the Gaussian
likelihood using $\chi^2=\sum_j\Delta_j^{\rm T}\mathsf{C}_j^{-1}\Delta_j$,
where $\Delta_j$ is the model prediction minus the mean vector for
sample $j$ and $\mathsf{C}_j$ is its covariance. For rapid evolution,
average the derivative over the window of Eq.~(3) in place of the
pivot approximation tested above.

\section{Tests on mocks}

\begin{figure*}[t]
\includegraphics[width=\textwidth]{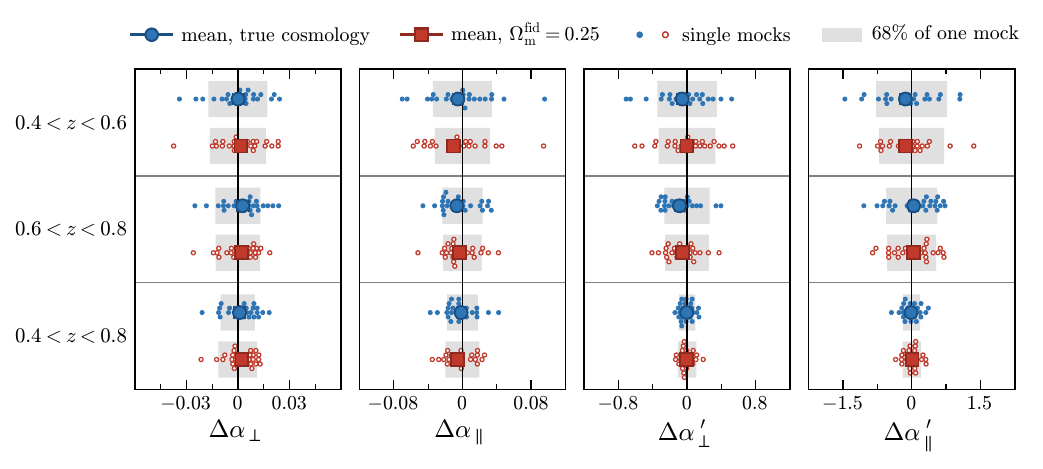}
\caption{Dilations and redshift derivatives relative to their expected
values in three redshift bins of the light-cone mocks. Large symbols
with error bars show the fit to the mean of 25 mocks, using the
covariance for one mock divided by 25. Small symbols show individual
best fits and gray bands show the $68\%$ uncertainty for one mock.
Blue circles use the true cosmology and red squares use
$\Omega_{\rm m}=0.25$, for which the expected $\aperp'$ and
$\apar'$ are approximately $-0.04$ and $-0.07$. Small symbols are
filled for the true cosmology and open for $\Omega_{\rm m}=0.25$.}
\label{fig:mocks}
\end{figure*}

\begin{figure*}[t]
\includegraphics[width=0.892\textwidth]{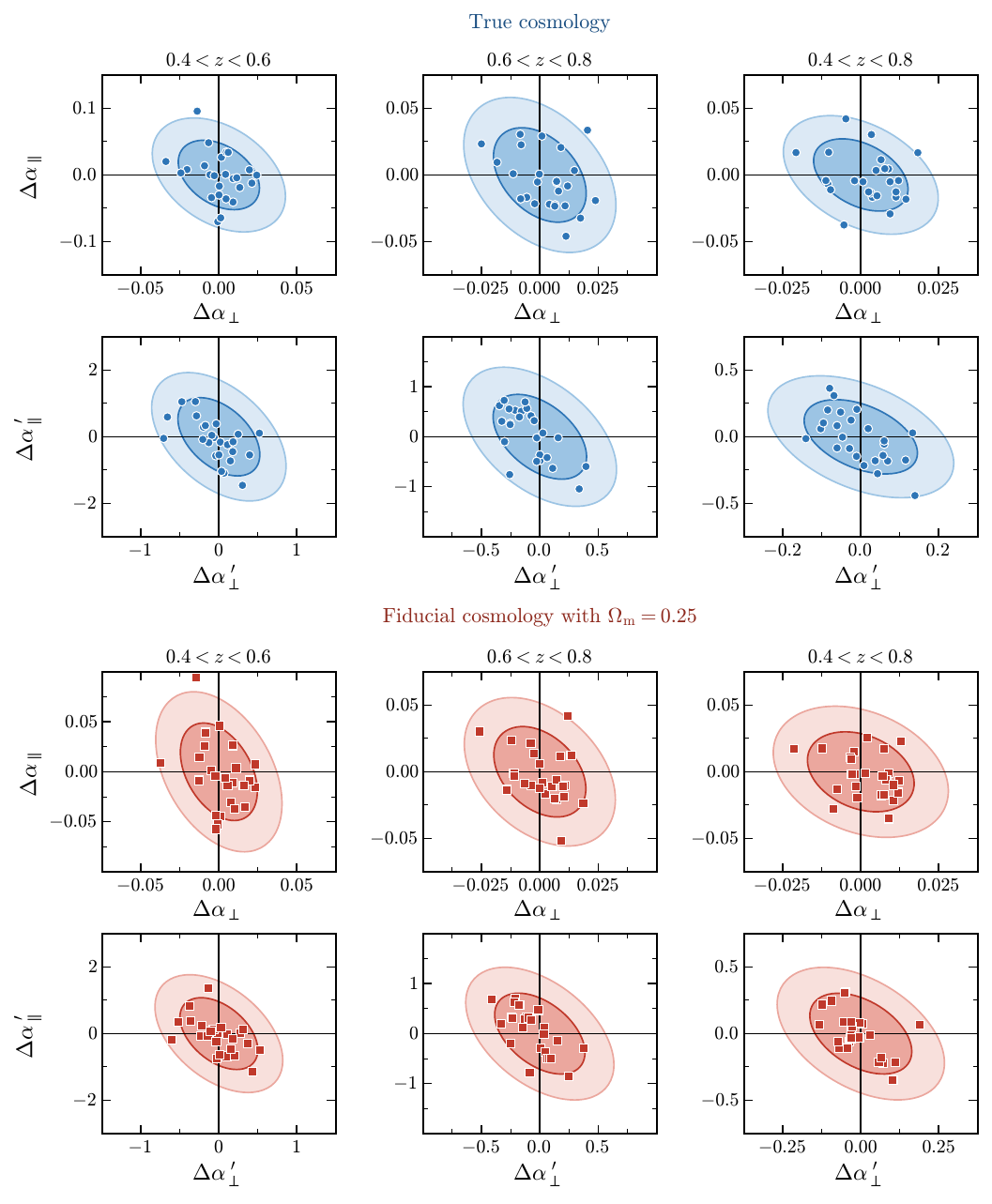}
\caption{Best-fit dilations and redshift derivatives for individual
mocks (symbols), relative to their expected values (lines).
Shading indicates regions expected to contain $68\%$ and $95\%$
of the mocks, based on the posterior for one mock. The upper two
rows use the true cosmology and the lower two use
$\Omega_{\rm m}=0.25$. The columns show the three redshift bins.}
\label{fig:mockcont}
\end{figure*}

\begin{figure*}[t]
\includegraphics[width=0.96\textwidth]{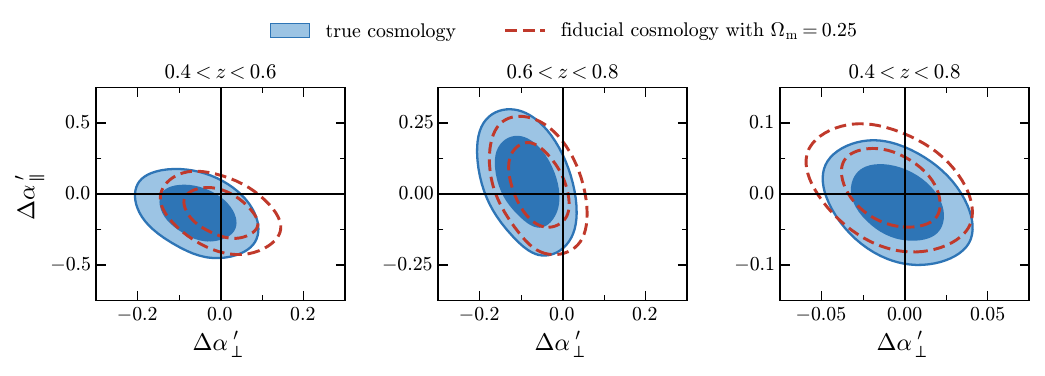}
\caption{Posterior contours ($68\%$ and $95\%$) for the dilation
slopes relative to their expected values (lines). We fit the mean
of the 25 mocks with the covariance for one mock divided by 25.
Filled contours use the true cosmology and dashed contours use
$\Omega_{\rm m}=0.25$.}
\label{fig:mockmean}
\end{figure*}

For the three redshift bins and two fiducial cosmologies described
in the Letter, Fig.~\ref{fig:mocks} compares the fitted dilations and
slopes with their expected values. Figure~\ref{fig:mockcont} shows
the individual best fits, and Fig.~\ref{fig:mockmean} shows the
slope posteriors for the mean of the 25 mocks. We omit the analogous
contours for the dilations because their uncertainties for the mean
are comparable to the grid spacing, $0.005$.
Table~\ref{tab:mocks} shows no significant bias in the recovered
dilations or slopes. The scatter across mocks is consistent with the
uncertainties for a single mock.

For these tests we draw random redshifts from the pooled redshift
distribution of all 25 mocks. Drawing them from the galaxies in each
sample, as in the data, imposes a radial integral constraint
\cite{deMattia2019}. We repeated the analysis for both fiducial
cosmologies using each mock's own redshift distribution. In units of
the uncertainty for one mock, the changes vary smoothly with $s$,
ranging from $-0.19$ to $-0.06$ for the monopole of $\xi$ and
from $+0.14$ to $+0.26$ for the quadrupole. The multipoles of $\xi'$
change by at most $0.12$ in the same units. The fitted dilations
shift by less than $0.2\%$. The largest slope shift is $0.20$ times
the uncertainty for one mock, or $1.9$ standard errors of the mean of
the 25 paired differences. With the constraint, the fits to the mean
recover the dilations to within $0.8\%$ and the slopes to within
$1.8\sigma$. At $0.6<z<0.8$, $\aperp'$ is low by $0.07$ and $0.08$
for the two fiducial cosmologies.

\begin{table*}[t]
\caption{Dilations and redshift derivatives from the fit to the mean
of 25 mocks, relative to their expected values, with uncertainties
on the mean. For the dilations we quote best-fit values. Their uncertainties are comparable to the grid spacing, $0.005$, and are approximate. The last column gives the mean $\chi^2$ of the
individual fits for $84$ degrees of freedom. The low value in the
last row reflects the overestimated covariance in this case
(see the discussion of covariance matrices below).}
\label{tab:mocks}
\begin{ruledtabular}
\begin{tabular}{ccccccc}
Redshift & $\Omega_{\rm m}^{\rm fid}$ & $10^3\,\Delta\aperp$ & $10^3\,\Delta\apar$ & $\Delta\aperp'$ & $\Delta\apar'$ & $\langle\chi^2\rangle$\\
\hline
$0.4<z<0.6$ & $0.3152$ & $+0.2\pm3.3$ & $-5.3\pm6.3$ & $-0.06\pm0.06$ & $-0.14\pm0.13$ & $84.3$\\
$0.4<z<0.6$ & $0.25$ & $+1.8\pm3.4$ & $-10.7\pm6.0$ & $-0.00\pm0.06$ & $-0.14\pm0.12$ & $86.5$\\
$0.6<z<0.8$ & $0.3152$ & $+2.8\pm3.5$ & $-6.5\pm5.1$ & $-0.09\pm0.05$ & $+0.04\pm0.10$ & $87.3$\\
$0.6<z<0.8$ & $0.25$ & $+2.1\pm3.2$ & $-3.7\pm4.7$ & $-0.06\pm0.05$ & $+0.03\pm0.10$ & $84.1$\\
$0.4<z<0.8$ & $0.3152$ & $+1.0\pm3.2$ & $-1.5\pm3.9$ & $-0.00\pm0.02$ & $-0.01\pm0.04$ & $86.3$\\
$0.4<z<0.8$ & $0.25$ & $+2.4\pm2.0$ & $-5.3\pm4.0$ & $-0.01\pm0.02$ & $+0.01\pm0.04$ & $68.9$\\
\end{tabular}
\end{ruledtabular}
\end{table*}

\section{Posteriors of the DR1 samples}

\begin{figure*}[t]
\includegraphics[width=\textwidth]{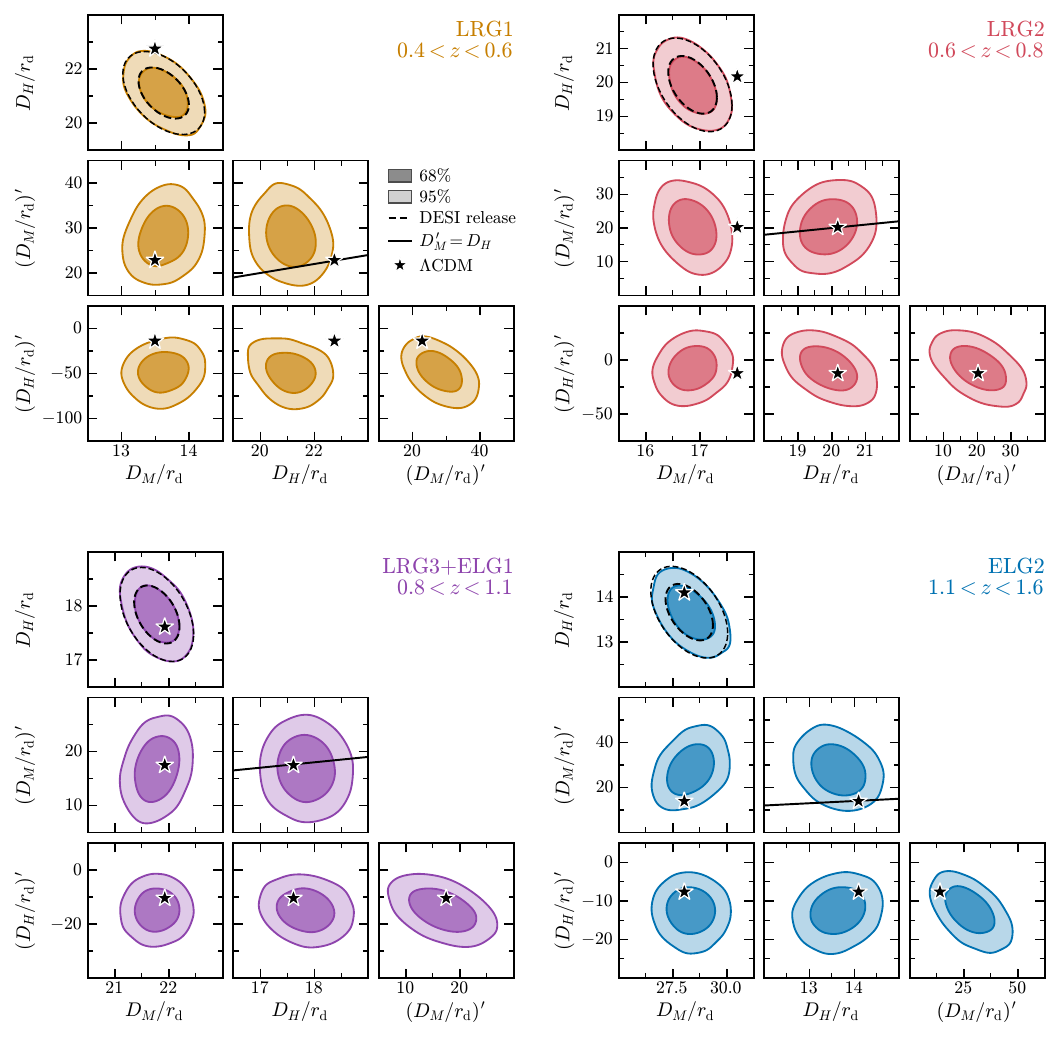}
\caption{Marginal posterior contours ($68\%$ and $95\%$) for all six
pairs of $D_M/\rd$, $D_H/\rd$, $\DMp$ and $\DHp$ in each anisotropic
DR1 sample. Dashed contours show the DESI distance measurements in
the Gaussian approximation with the released statistical covariance.
Stars mark the Planck $\Lambda$CDM predictions. The solid line shows
the flat-universe relation $\DMp=D_H/\rd$ when the small difference
between $z_{\rm eff}$ and $\zs$ is neglected.}
\label{fig:post}
\end{figure*}

\begin{figure}[t]
\centering
\includegraphics[width=\columnwidth]{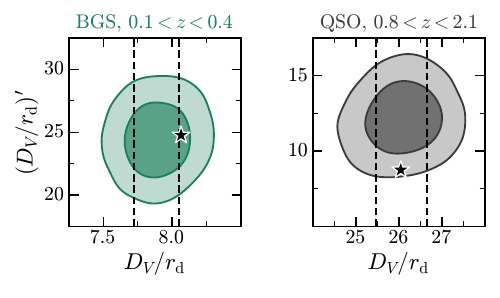}
\caption{Posterior contours ($68\%$ and $95\%$) for $D_V/\rd$ and
$\DVp$ in BGS and QSOs. Dashed lines bound the DESI $68\%$ interval
for $D_V/\rd$. Stars mark the Planck $\Lambda$CDM predictions.}
\label{fig:postdv}
\end{figure}

Figure~\ref{fig:post} shows all two-dimensional marginal posteriors
for the four anisotropic samples. Figure~\ref{fig:postdv} shows
the corresponding results for BGS and QSOs. The standard BAO fit uses
the DESI data vector and covariance. In the transverse and radial
variables, the largest absolute distance--slope correlation is $0.42$ for $D_H/\rd$ and $\DHp$ in
LRG2 (Table~\ref{tab:corr}). The correlations of $D_V/\rd$ with
$\DVp$ are $+0.07$ for BGS and $+0.11$ for QSOs.

\begin{table*}[t]
\caption{Transverse and radial measurements for the four anisotropic
samples in Fig.~2. Here $M=D_M/\rd$, $H_d=D_H/\rd$ and primes denote
redshift derivatives. Redshifts, uncertainty conventions and the
predictions in parentheses follow Table~I. Each of the last six columns
gives the Pearson correlation of the indicated pair, computed from
all posterior draws before the tail cut.}
\label{tab:corr}
\setlength{\tabcolsep}{2pt}
\begin{ruledtabular}
\begin{tabular}{lcccccccccc}
Tracer & $M$ & $H_d$ & $M'$ & $H_d'$ & $M,H_d$ & $M,M'$ & $M,H_d'$ & $H_d,M'$ & $H_d,H_d'$ & $M',H_d'$\\
\hline
LRG1 & $13.62\pm0.24$ & $21.13\pm0.60$ & $28.0\pm4.4\;(22.8)$ & $-48\pm15\;(-13.9)$ & $-0.46$ & $+0.18$ & $+0.11$ & $-0.16$ & $-0.21$ & $-0.44$ \\
LRG2 & $16.86\pm0.30$ & $19.91\pm0.56$ & $20.3\pm5.5\;(20.2)$ & $-8\pm14\;(-12.4)$ & $-0.41$ & $-0.26$ & $+0.17$ & $+0.19$ & $-0.42$ & $-0.48$ \\
LRG3+ELG1 & $21.78\pm0.27$ & $17.85\pm0.35$ & $16.8\pm4.1\;(17.5)$ & $-14.9\pm5.4\;(-10.4)$ & $-0.42$ & $+0.22$ & $+0.02$ & $-0.05$ & $-0.15$ & $-0.43$ \\
ELG2 & $28.32\pm0.73$ & $13.64\pm0.40$ & $27.9\pm7.4\;(14.0)$ & $-12.6\pm4.1\;(-7.7)$ & $-0.46$ & $+0.30$ & $-0.03$ & $-0.25$ & $+0.19$ & $-0.50$ \\
\end{tabular}
\end{ruledtabular}
\end{table*}

\section{Checks of the DR1 measurement}

Our $\xi$ agrees with the DESI release \cite{DESIDR1}. The $\chi^2$
of the difference, evaluated with the released covariance, is
\XICHITEXT. These values are consistent with noise from the random
catalogs alone. Including FKP weights in the reconstruction density
field raises this $\chi^2$ to $5$--$14$ for the three LRG bins.
The variance across pairs of random catalogs is \KLO\ to \KHI\
times that expected from their number. We include this noise in the
covariance. After averaging, the randoms contribute at most
\RANFRAC\ of the variance.

The standard fit uses the DESI correlation functions and covariances
for catalog version 1.5, recommended for clustering measurements
\cite{DESIDR1}. The published BAO analysis \cite{DESI2024III} used
version 1.2. The two sets of measurements differ by up to
$0.7\sigma$ for $\aperp$ of the ELGs. Reference~\cite{DESI2024II}
describes the catalog differences. Fitting the same model to our
own $\xi$ gives a total $\chi^2$ of \DRCHIOWN\ for \DRDOFSTD\
degrees of freedom.

We repeated the fits with two alternative broadbands for $\xi'$.
The reduced model uses one constant per multipole. The extended
model adds terms proportional to $1/s$ and $1/s^2$ to the baseline
in each multipole. All three choices give consistent slopes in the
mocks, with no significant bias. For DR1, the reduced model shifts
the slopes by less than $\BBCONST\sigma$. The extended model lowers
the total $\chi^2$ by $\BBPOLYCHI$ for $20$ additional parameters
(four per anisotropic sample and two per isotropic sample). The
shifts are below $\BBPOLY\sigma$ except in LRG1 ($0.4<z<0.6$),
where $\DMp$ and $\DHp$ shift by $\BBLRGM\sigma$ and
$\BBLRGH\sigma$, respectively. Changing only the LRG1 broadband
for $\xi'$ moves the inverse-area gain in Fig.~3 from $50\%$ to
$47\%$ for the constant model and $61\%$ for the extended model.
Estimating the radial selection from the data can suppress radial
modes \cite{deMattia2019}. In the mock tests above, the resulting
changes in the multipoles are smooth and the slopes agree within
the precision of the test.

The following grid and imaging checks, like the normalization test
above, used the earlier covariance estimate, before we recomputed
the line of sight about the observer. We quote shifts in units
of the corresponding uncertainties.

Weighting the $(\aperp,\apar,\dd\beta)$ grid by the joint likelihood
of $\xi$ and $\xi'$ in place of the likelihood of $\xi$ alone
changes the LRG1 and LRG2 slopes by at most $0.09\sigma$ and their
uncertainties by at most $2.5\%$. The distances shift by up to
$0.28\sigma$.

We removed imaging weights from both galaxies and randoms during
reconstruction and pair counting. The LRG1 and LRG2 slopes shift by
at most $0.27\sigma$. For ELG2, $\xi_0$ changes by about $20\sigma$,
$\DMp$ and $\DHp$ shift by $-0.30\sigma$ and $+0.79\sigma$,
respectively, and the distances shift by at most $0.15\sigma$.
Replacing the default ELG imaging weights with the catalog's
random-forest weights \cite{Ross2025} shifts the ELG2 slopes by
$-0.15\sigma$ and $+0.10\sigma$, respectively. Both tests use the
central damping scales.

In the combined LRG3+ELG1 sample, changing tracer fractions can
alter the clustering amplitude and redshift-space distortions.
The free slopes in Eq.~(12) allow for smooth changes in both.
A population-dependent shift of the acoustic peak would require a
separate test, such as reweighting the tracers to keep their
relative contributions fixed. A residual damping scale $\Sigma$
that evolves after reconstruction would contribute
$\Sigma'\partial_\Sigma\xi$ to the slope. We vary $\Sigma$ but
fix $\Sigma'=0$.

\textit{Quasar redshifts.}---Redshift-dependent radial smearing can
affect the slope even at fixed mean damping. For independent,
zero-mean Gaussian errors, let $v$ be the variance of the radial
displacement of one quasar. The power spectrum acquires a factor
$\exp(-k_\parallel^2v)$, so a gradient $g=\dd v/\dd z$ contributes
$g\,\partial^2\xi/\partial s_\parallel^2$ to $\xi'$.

For an illustrative monopole test we approximate this response by
$g\,c_2(\partial_s^2+2s^{-1}\partial_s)\xi_0$, with $c_2=0.404$
from the Kaiser-weighted mean of $\mu^2$. Holding the $\xi_0$ fit
fixed, we project this response onto the local dilation template
$s\,\partial_s\xi_0/\alpha_V$ using the conditional covariance,
marginalizing over the amplitude slope and broadband terms.
For $g=10\,(h^{-1}{\rm Mpc})^2$ per unit redshift the shift in
$\DVp$ is $-0.030$, or $-0.021$ times its local uncertainty.
This example neither calibrates $g$ nor tests a drift in the mean
redshift error. Repeat spectra can constrain the width in redshift
slices. QSO redshift differences have extended tails \cite{He2026},
so their rms depends on the $|\Delta z|$ cut. A calibration should
vary this cut and test the tails separately.

\section{Covariance matrices}
\label{sec:cov}

\textsc{RascalC} expresses the covariance between correlation
function bins $a$ and $b$ as
\begin{equation}
C_{ab}={}^{4}C_{ab}+\alpha_{\rm SN}\,{}^{3}C_{ab}+\alpha_{\rm SN}^{2}\,{}^{2}C_{ab},
\label{eq:rascalc}
\end{equation}
where the three terms integrate over four, three and two points
drawn from the random catalog. The pairs $(i,j)$ and $(k,l)$ fall
in bins $a$ and $b$ and share zero, one or two points, respectively.
The integrands include the catalog weights and the measured
correlation function. The factor $\alpha_{\rm SN}$ rescales the
shot noise \cite{OConnell2016,Philcox2020,Rashkovetskyi2023}.
For the estimator in Eq.~(1), each pair $(i,j)$ in an $(s,\mu)$
bin $a$ carries the additional weight
\begin{equation}
m_a(i,j)=\frac{t_{ij}-\langle t\rangle_a}
{\langle t^2\rangle_a-\langle t\rangle_a^2},
\label{eq:mark}
\end{equation}
where $t_{ij}=(z_i+z_j)/2-z_{\rm c}$ and the averages are those of
Eq.~(2) in bin $a$. We multiply each integrand in
Eq.~(\ref{eq:rascalc}) by $m_a(i,j)$ if the first pair enters $\xi'$
and by $m_b(k,l)$ if the second does. We run the code three times
with the same random points and seed, marking neither pair, the
first pair or both. These runs give the covariance of $\xi$, the
cross-covariance of $\xi'$ with $\xi$ and the covariance of $\xi'$,
respectively. Marking only the second pair would give the transpose
of the cross-covariance.

We bin pairs in $(s,\mu)$ and project onto the monopole and quadrupole
as in the Legendre-projected mode of \textsc{RascalC}
\cite{Rashkovetskyi2025}. Both the measurements and the covariance
integrals place the observer at the origin, with line of sight
parallel to $\boldsymbol{x}_i+\boldsymbol{x}_j$. Translating only
the random points preserves $s$ but changes $\mu$, affecting both
the multipole projection and the weight assigned to the pair.
We use unshifted randoms and assign the redshift weight of each
object's slice. The covariance integrals use a post-reconstruction
estimate of $\xi(s,\mu)$ in 20 angular bins, compared with 100 for
the measurements.

We assume the same shot-noise rescaling in all three covariance
blocks. The signed weights can change the redshift dependence of
non-Gaussian terms in each block. The mock tests below do not
calibrate the blocks separately.

Each run comprises $768$ Monte Carlo loops grouped into $16$
subsamples. We draw $5$, $10$ and $20$ cells for the second, third
and fourth points, respectively (the \textsc{RascalC} parameters
$N_2$, $N_3$ and $N_4$). We set the input correlation function to zero
beyond $160\Mpch$. We compute the matrices for $\ell=0,2$ in $30$
bins of width $4\Mpch$ over $40<s<160\Mpch$ and retain the bins
used in the fit. Scatter across subsamples measures Monte Carlo
noise at fixed angular binning. Storing the three terms of
Eq.~(\ref{eq:rascalc}) separately allows us to change the shot-noise
rescaling without repeating the integration. The covariance matrices
of $\xi$ and $\xi'$ are positive definite for all samples.

We adopt the DESI jackknife estimates of the shot-noise factors \cite{Rashkovetskyi2025} where
available. For QSOs and LRG3+ELG1 we retain the factors originally
calibrated against the released variance of $\xi$ \cite{DESIDR1}.
For the mocks, $\alpha_{\rm SN}=1.2$ accounts for random catalogs
five times as dense as the galaxies. We rescale the matrices
computed for the full simulation octant by the area ratio, $1.27$.
The predicted variance agrees comparably well with the scatter
among the 25 mocks for $\xi$ and $\xi'$. Averaged over the fitting
range, the variance ratio lies between \MOCKVARXI\ for the
multipoles of $\xi$ and between \MOCKVARDXI\ for those of $\xi'$.

To test each covariance block on the diagonal, we compute the $\chi^2$ of each mock
relative to the mock mean using the \textsc{RascalC} covariance.
With $52$ data points and 25 mocks, the expected mean is
$52(1-1/25)\simeq50$. We find values between \MOCKCHIXI\ for $\xi$
and between \MOCKCHIDXI\ for $\xi'$, except in the wide bin with
$\Omega_{\rm m}=0.25$. There the values are $38$ and $42$,
respectively, indicating a covariance overestimate of about $25\%$.
The quoted uncertainties for this case are conservative, and the
mean $\chi^2$ of the individual fits is $69$. The absolute
cross-correlations between bins of $\xi$ and $\xi'$ are below
\MOCKXCORR\ for the mocks, consistent with their scatter, and below
$0.13$ for the DESI samples.

\begin{table}[t]
\caption{DESI DR1 BAO constraints from distances alone and with
redshift derivatives added (medians and $68\%$ uncertainties).}
\label{tab:cosmo}
\begin{ruledtabular}
\begin{tabular}{llcc}
Model & & Distances & + derivatives\\
\hline
$\Lambda$CDM + $\Omega_K$ & $\Omega_K$ & $0.083\pm0.074$ & $0.106\pm0.073$\\
$w_0w_a$CDM & $\Omega_{\rm m}$ & $0.48\pm0.10$ & $0.43\pm0.08$\\
 & $w_0$ & $0.8\pm1.0$ & $0.3\pm0.8$\\
 & $w_a$ & $-6.6\pm3.5$ & $-4.6\pm2.7$\\
\end{tabular}
\end{ruledtabular}
\end{table}

\section{Prediction for the motion of the BAO ring}

Figure~1(a,b) illustrates a change of coordinates. We hold angular
and redshift separations fixed and convert them to lengths using
distances at $z_{\rm ref}$. In these coordinates
$\xi(s_\perp,s_\parallel)=\xi_{\rm c}(q_\perp s_\perp,q_\parallel s_\parallel)$,
where $\xi_{\rm c}$ is the comoving correlation function,
$q_\perp=D_M(z)/D_M(z_{\rm ref})$ and $q_\parallel=D_H(z)/D_H(z_{\rm ref})$.
If the comoving BAO feature is stationary, its apparent motion gives
\begin{equation}
\xi'=\frac{\dd\ln D_M}{\dd z}\,
\frac{\partial\xi_{\rm c}}{\partial\ln s_\perp}
+\frac{\dd\ln D_H}{\dd z}\,
\frac{\partial\xi_{\rm c}}{\partial\ln s_\parallel}.
\label{eq:ring}
\end{equation}
For $\xi_{\rm c}$ we use the BAO part of the template in the End
Matter, with $b$ and $\dd\beta$ fitted to the mock $\xi$. The
simulation cosmology fixes the two logarithmic distance derivatives.
We average over three redshift windows of width $0.2$, centered at
$z=0.55$, $0.75$ and $0.95$. Our template dilates the power spectrum
without a volume factor, which multiplies the BAO feature in
configuration space by $\aperp^2\apar$. We remove this factor
from the prediction because a coordinate dilation of the
dimensionless correlation function has no such prefactor
\cite{Blazek2014}. In the fits, the amplitude and broadband
terms absorb it.

For the measurement, we remove the smooth part of $\xi'$. In each of 20 $\mu$ bins we fit a cubic polynomial in $s$ to $s^2\xi'$ over $32<s<76$ and $124<s<156\Mpch$ and subtract it. Figure~1(a) shows the result after Gaussian smoothing with a width of $2.5\Mpch$. For display, we blank the map at $s<30\Mpch$ and fade it linearly to zero between $110$ and $118\Mpch$. We apply the same smoothing and fading to the prediction. Figure~1(b) uses the monopole and quadrupole of the same subtracted $\xi'$, without smoothing or fading.

As a separate check we fit an overall amplitude for this prediction
to the monopole and quadrupole of $\xi'$ in each mock over
$50<s<150\Mpch$. The mean of the 25 amplitudes is $1.03\pm0.06$.
Fitting separate amplitudes for the two terms of Eq.~(\ref{eq:ring})
gives $1.03\pm0.07$ and $0.99\pm0.22$, respectively. The BAO
amplitude in the mocks evolves as $\dd\ln A/\dd z\simeq-0.1$
between windows. Including this evolution changes the fitted
amplitudes by less than $0.02$.

\section{Cosmological fits}

All models vary $\Omega_{\rm m}$ and $H_0\rd$. Unless varied,
$\Omega_K$, $w_0$ and $w_a$ are fixed at $0$, $-1$ and $0$,
respectively. The expansion rate is
\begin{multline}
\frac{H^2}{H_0^2}=\Omega_{\rm m}(1+z)^3+\Omega_K(1+z)^2\\
+(1-\Omega_{\rm m}-\Omega_K)\,(1+z)^{3(1+w_0+w_a)}\,e^{-3w_az/(1+z)},
\end{multline}
where we neglect radiation. We compute the radial comoving
distance $\chi$ by Gauss--Legendre quadrature. We use
$D_M'=D_H\cos(\sqrt{-\Omega_K}\,H_0\chi/c)$ for $\Omega_K\leq0$,
$D_M'=D_H\cosh(\sqrt{\Omega_K}\,H_0\chi/c)$ for $\Omega_K>0$ and
$D_H'=-D_H H'/H$ in both cases. We evaluate distances at
$z_{\rm eff}$ and derivatives at $\zs$. Each sample contributes
an independent Gaussian in $(D_M/\rd,D_H/\rd,\DMp,\DHp)$ or
$(D_V/\rd,\DVp)$. We apply the tail cut only to the components
in each fit before computing the mean and covariance. In
distance-only fits the cut therefore uses distances alone.
All fits include the independent DESI DR1 Lyman-$\alpha$ BAO
measurement at $z=2.33$,
$D_M/\rd=39.71\pm0.94$ and $D_H/\rd=8.52\pm0.17$, with a correlation
coefficient of $-0.48$ \cite{DESI2024VI,DESI2024IV}.
We integrate the posterior on a grid, marginalizing over $h\rd$ with
$h=H_0/(100\,{\rm km\,s^{-1}\,Mpc^{-1}})$. We use flat priors
$0.01<\Omega_{\rm m}<0.99$, $-0.8<\Omega_K<0.8$, $-3<w_0<4$,
$-20<w_a<5$ and $50<h\rd/{\rm Mpc}<150$.
We compute each $95\%$ area by summing grid-cell areas in order
of decreasing marginalized posterior density until the enclosed
probability reaches $95\%$. Refining the $(w_0,w_a,\Omega_{\rm m})$
grid from $280\times500\times238$ to $420\times750\times294$
cells changes the gain in inverse area by less than 0.05 percentage
points. Table~\ref{tab:cosmo} gives the DESI DR1 BAO constraints
on two extensions of $\Lambda$CDM. The curves in Fig.~2 use the
best fit to distances alone in flat $w_0w_a$CDM,
$\Omega_{\rm m}=0.4732$, $w_0=0.719$, $w_a=-6.136$ and
$h\rd=84.09\,{\rm Mpc}$. These are the parameters at the
likelihood maximum, distinct from the marginal estimates in the table.

\begin{figure*}[t]
\centering
\includegraphics[width=0.915\textwidth]{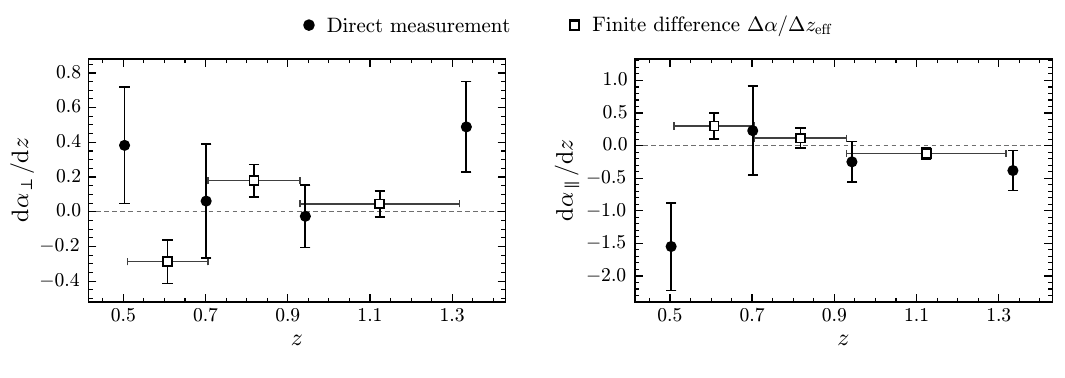}
\caption{Transverse (left) and radial (right) dilation slopes in
DESI DR1. Filled circles show direct measurements at the pivots $\zs$
of the four anisotropic samples. Open squares show finite differences
at the midpoints of adjacent effective redshifts. Horizontal bars span
the two redshifts used in each difference. Only the vertical bars
indicate statistical uncertainties ($1\sigma$).}
\label{fig:finite}
\end{figure*}

\begin{table*}[t]
\caption{Interpolated direct slopes $L_i$ and finite differences
$F_i$ at the interval midpoints. Samples 1--4 are LRG1, LRG2,
LRG3+ELG1 and ELG2. The variance in the last column includes
$-2\,{\rm Cov}(L_i,F_i)$. Adjacent intervals share an endpoint.}
\label{tab:fdcheck}
\begin{ruledtabular}
\begin{tabular}{ccccccc}
Pair & $z_{\rm mid}$ & $i$ & $L_i$ & $F_i$ & $\rho(L_i,F_i)$ & $(L_i-F_i)/\sigma(L_i-F_i)$\\
\hline
1--2 & 0.608 & $\perp$ & $0.213\pm0.234$ & $-0.288\pm0.126$ & $-0.20$ & $+1.74$\\
& & $\parallel$ & $-0.611\pm0.482$ & $0.302\pm0.199$ & $-0.13$ & $-1.68$\\[2pt]
2--3 & 0.818 & $\perp$ & $0.019\pm0.190$ & $0.179\pm0.093$ & $+0.27$ & $-0.85$\\
& & $\parallel$ & $-0.001\pm0.385$ & $0.116\pm0.154$ & $+0.27$ & $-0.31$\\[2pt]
3--4 & 1.124 & $\perp$ & $0.212\pm0.155$ & $0.045\pm0.074$ & $+0.13$ & $+1.02$\\
& & $\parallel$ & $-0.310\pm0.219$ & $-0.118\pm0.090$ & $+0.17$ & $-0.87$\\
\end{tabular}
\end{ruledtabular}
\end{table*}

In flat $w_0w_a$CDM, adding the derivatives reduces the $95\%$ areas
in $(w_0,w_a)$ and $(\Omega_{\rm m},w_a)$ by $33\%$ and $31\%$,
respectively. The reductions in $(\Omega_{\rm m},w_0)$, $(w_0,H_0\rd)$
and $(w_a,H_0\rd)$ are $21\%$, $24\%$ and $25\%$.
The area in $(\Omega_{\rm m},H_0\rd)$ increases by $1\%$.
The central $68\%$ intervals for $\Omega_{\rm m}$, $w_0$ and $w_a$ narrow
by $19\%$, $23\%$ and $24\%$, respectively.
A Fisher forecast at the fiducial $\Lambda$CDM cosmology gives
area reductions of $11$--$13\%$ across the six planes,
$6\%$ for constant $w$ and $3$--$5\%$ for $\Lambda$CDM with
or without curvature.

The inverse $95\%$ area in $(w_0,w_a)$ increases by $50\%$.
The alternative measure $[\det{\rm Cov}(w_0,w_a)]^{-1/2}$ increases
from $1.83$ to $2.70$ ($47\%$).
Replacing the measurements by the fiducial $\Lambda$CDM predictions
at fixed covariance gives gains of $17\%$ and $16\%$,
respectively.

\section{Within-bin slopes and finite differences}
\label{sec:finite}

\begin{figure*}[t]
\centering
\includegraphics[width=0.975\textwidth]{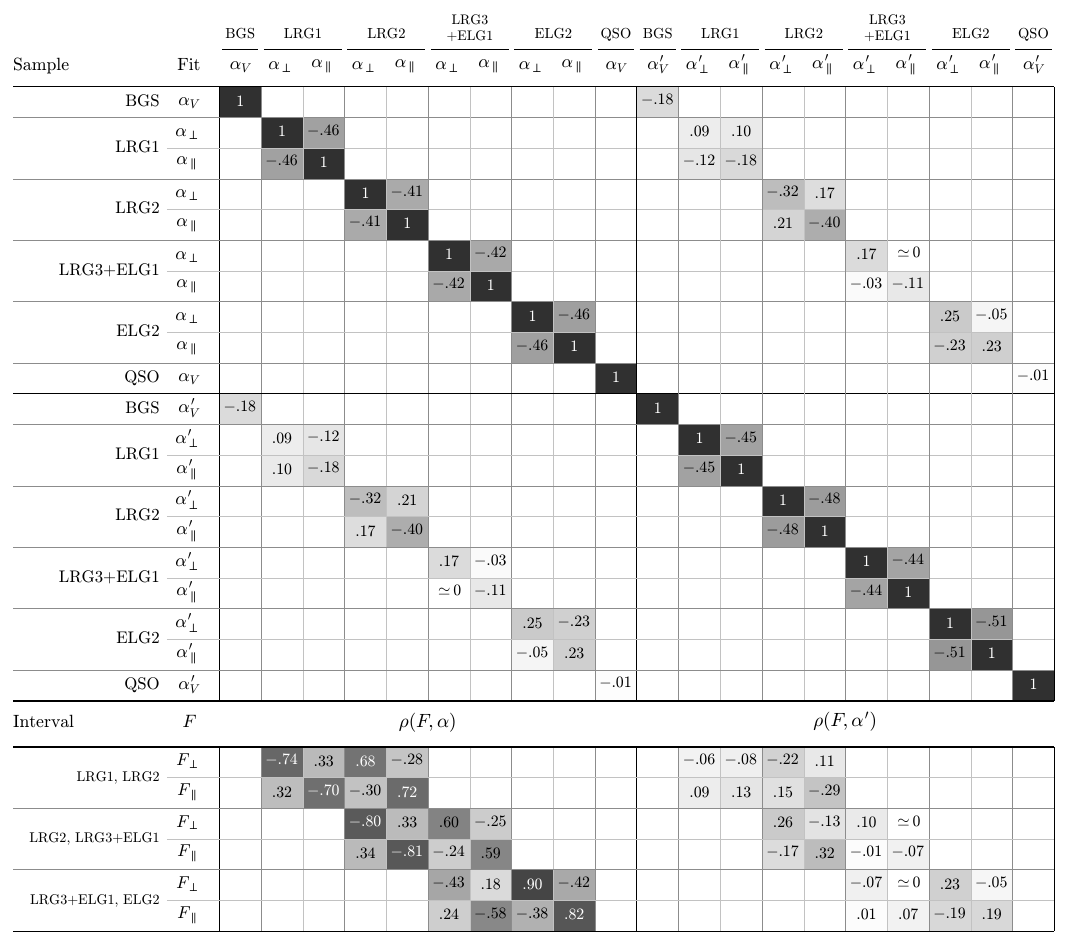}
\caption{Correlations $R_{ab}=C_{ab}/\sqrt{C_{aa}C_{bb}}$ among
ten dilations and ten slopes, with six additional rows for the finite
differences. We transform the Gaussian summaries after the tail cut.
Here $\alpha_V$ denotes the isotropic dilation. Blank cells reflect
the assumed independence of samples. Shading gives $|R_{ab}|$, and
$\simeq0$ denotes $|R_{ab}|<0.005$. The separate Lyman-$\alpha$
likelihood is omitted.}
\label{fig:jointcorr}
\end{figure*}

For $i=\perp,\parallel$, Fig.~\ref{fig:finite} compares direct
measurements of $\alpha'_i$ with slopes between adjacent dilations.
Let $z_j$ be the effective redshift of sample $j$ and $z_{\star j}$
its derivative pivot. At $z_{\rm mid}=(z_j+z_{j+1})/2$ we define
\begin{align}
 F_i&=\frac{\alpha_{i,j+1}-\alpha_{i,j}}{z_{j+1}-z_j},\nonumber\\
 L_i&=(1-u)\,\alpha'_{i,j}+u\,\alpha'_{i,j+1},\nonumber\\
 u&=\frac{z_{\rm mid}-z_{\star j}}{z_{\star,j+1}-z_{\star j}}.
\label{eq:fdcheck}
\end{align}
The finite difference $F_i$ averages the slope between two
effective redshifts. The estimate $L_i$ interpolates two direct
slopes, each with the window of Eq.~(3). In the point approximation
the two expectations agree for any quadratic $\alpha_i(z)$.
More general histories can give different results because the
windows differ. The comparison tests smooth evolution at the
precision of the data.

We transform the Gaussian summaries to $(\alpha,\alpha')$ by
inverting Eq.~(4) with
$\alpha(\zs)=\alpha(z_{\rm eff})+(\zs-z_{\rm eff})\alpha'$.
Writing $F=A\boldsymbol{\alpha}$ and $L=B\boldsymbol{\alpha}'$
for the linear maps in Eq.~(\ref{eq:fdcheck}), we obtain
\begin{align}
 C_\Delta={}&B C_{\alpha'\alpha'} B^{\rm T}+A C_{\alpha\alpha} A^{\rm T}\nonumber\\
 &-B C_{\alpha'\alpha} A^{\rm T}-A C_{\alpha\alpha'} B^{\rm T}
\label{eq:fdcov}
\end{align}
for $\Delta=L-F$. This retains correlations between directions
and between intervals sharing an endpoint. For the six differences
in Table~\ref{tab:fdcheck}, $\Delta^{\rm T} C_\Delta^{-1}\Delta=9.87$
for six degrees of freedom ($p=0.13$). The transverse and radial
projections give $\chi^2=8.36$ ($p=0.039$) and $4.67$ ($p=0.20$),
respectively, each for three degrees of freedom. These projections
are correlated. We find mild tension in the transverse projection
and no significant discrepancy overall.

\textit{What the first moment adds.}---At fixed $(s,\mu)$, adding
$g(s,\mu)(z-\bar z)$ to $\xi$ leaves its weighted mean unchanged
but shifts the slope in Eq.~(1) by $g$. A moving peak contributes
such a term to first order. Finite differences of bin-averaged
dilations cannot recover this component. We use them only for
this check. Finer slices can recover the evolution if the relevant
pairs and their covariance are retained.

The largest absolute correlation of a direct dilation slope is
$0.40$ with a dilation and $0.32$ with a finite difference
(Fig.~\ref{fig:jointcorr}). Adding the slopes suppresses the tail
of the distance-only posterior in Fig.~3. With the priors above,
$P(w_a<-10)$ falls from $18\%$ to $3\%$. In a separate test
restricting both fits to $w_a>-10$, the inverse area increases
by $9\%$. This prior removes the tail that the slopes
exclude. Widening the prior leaves the gain unchanged. With $w_a>-40$ it
remains $50\%$, because only $0.1\%$ of the distance-only posterior lies
at $w_a<-20$. Raising the upper bound on $w_0$ from $4$ to $7$ gives
$52$--$53\%$.

\textit{Expected gain.}---The gain measured in DR1 is larger than is
typical. We simulated $1000$ data sets by adding noise drawn from the
DR1 covariance to the distances and slopes of the fiducial cosmology,
and analyzed each in the same $w_0w_a$CDM model with the same priors.
Only the input cosmology is $\Lambda$CDM. The fitted model is
$w_0w_a$CDM throughout. The gain has a median of $17\%$ and a $68\%$
range from $2\%$ to $36\%$, and reaches $50\%$ in $6\%$ of the
simulations. Keeping the DR1 distances and simulating only the slopes,
conditional on these distances, raises the median to $28\%$, because
the distance-only posterior of DR1 has a long tail toward $w_a<-10$.
The remaining difference is a fluctuation of the measured slopes.
Adding the slopes of BGS, LRG1 or QSOs alone gives gains of $16\%$,
$16\%$ and $10\%$, respectively. Each of the other three samples
changes the area by at most $3\%$. The BGS slope alone lowers
$P(w_a<-10)$ from $18\%$ to $8\%$. These tests use a coarser grid,
on which the DR1 gain is $49.7\%$.

\end{document}